\documentclass[%
 reprint,
superscriptaddress,
nofootinbib,
 amsmath,amssymb,
 aps,
pra,
]{revtex4-2}

\usepackage[justification=Justified]{caption}
\usepackage{graphicx}
\usepackage{dcolumn}
\usepackage{bm}
\usepackage{gensymb}
\usepackage[dvipsnames]{xcolor}
\usepackage[colorlinks=true]{hyperref}
\hypersetup{
    colorlinks=true,
    linkcolor=Green,
    citecolor=blue,
    filecolor=magenta,      
    urlcolor=cyan,
    }

\usepackage{subcaption}

\newcommand{\sixJ}[6]{ \begin{Bmatrix}
  #1 & #2 & #3 \\
  #4 & #5 & #6 
 \end{Bmatrix}}

\newcommand{\redMs}[3]{ M_{#1#3} }

\begin{document}

\preprint{APS/123-QED}

\title{Nuclear shapes: the Kumar-Cline lens
}

\author{Dorian~Frycz}
\email{dorianfrycz@fqa.ub.edu}
\affiliation{%
 Departament de F\'isica Qu\`antica i Astrof\'isica, Universitat de Barcelona, 08028 Barcelona, Spain
}
\affiliation{
Institut de Ci\`encies del Cosmos, Universitat de Barcelona, 08028 Barcelona, Spain
}
%\affiliation{Facultat de Física, Universitat de Barcelona, 08028 Barcelona, Spain}

\author{Alfredo~Poves}%
\email{alfredo.poves@uam.es
}
\affiliation{%
Departamento de Física Teórica and IFT-UAM/CSIC,
Universidad Autónoma de Madrid, 28049 Madrid, Spain
}%

\author{Javier~Men\'endez}%
\email{menendez@fqa.ub.edu}
\affiliation{%
 Departament de F\'isica Qu\`antica i Astrof\'isica, Universitat de Barcelona, 08028 Barcelona, Spain
}%
\affiliation{
Institut de Ci\`encies del Cosmos, Universitat de Barcelona, 08028 Barcelona, Spain
}

\date{\today}

\begin{abstract}
We present a novel exact framework to calculate nuclear shape invariants for states with any total angular momentum, including half-integer values for odd-mass nuclei, in the laboratory frame of reference. Our approach does not involve summing over excited states, but calculating sum rules and expectation values of the quadrupole operator. Within this framework, we study various systems with the nuclear shell model. For $^{48}$Cr and the odd-mass $^{49}$Cr, our results reveal that their rotational bands are remarkably well described by a common shape up to the onset of backbending. Likewise, the coexisting deformed and superdeformed states in $^{40}$Ca are associated with a common shape across each band. These shapes are consistent with projected generator coordinate method (PGCM) calculations based on deformed Hartree-Fock-Bogoliubov intrinsic states. We also deal with the invariants of nuclei with vibrational spectra, taking $^{124}$Te as a test case, and we compute an octupole invariant for the first time, for the $^{40}$Ca ground state. For the $^{48}$Cr $2^+_1$ state, a comparison with the invariants computed by summing over intermediate states indicates that only a few states for each angular momentum, including odd values, are sufficient to obtain converged deformation parameters $\beta$ and $\gamma$.
%, while the dispersions converge more slowly.
\end{abstract}

\maketitle

\section{\label{Sec:Introduction}Introduction}
It is common jargon in nuclear structure to refer to atomic nuclei as spherical or deformed~\cite{Heyde:2011pgw,Garrett:2021kfb,Leoni:2024ivw}, and even to associate them with more complex shapes such as pear-~\cite{Gaffney:2013sbk} or bowling pin-like~\cite{Giacalone:2024luz}. Nevertheless, the concept of deformation is defined in the intrinsic frame of reference of the nucleus, where the shape is characterized by the Bohr-Mottelson deformation parameters $\beta$ and $\gamma$ \cite{Bohr_Mottelson}. This description is routinely applied in the mean-field context~\cite{Bender:2003jk,Niksic:2011sg,Robledo:2018cdj,Yao:2021wst}, where rotational invariance is broken and intrinsic states appear naturally. Recently, bases of deformed states are also used in variational large-scale shell-model calculations~\cite{Otsuka:2016uyv,Shimizu:2020zcl,Dao:2025ntl,frycz2024shell}. However, for symmetry-conserving or symmetry-restored frameworks, the link to deformation remains hidden. For instance, the  ground states of even-even nuclei are {isotropic}. In these states, the traces of deformation are typically inferred from electromagnetic transitions that connect them with excited states \cite{Verney:2025efj}. The scenario is more complex as different deformations coexist in the same nucleus, a phenomenon known as shape coexistence. 

Historically, the relation between intrinsic and laboratory frames of reference has been accomplished through the perfect axial rotor assumption. In this model, the excitation energies, $E$, depend on the total angular momentum, $J$, as
\begin{align}
      E(J)&=  \frac{J (J+1)
      %\hbar^2
      }{2I} \ , \label{Energies} 
     %E(J)&= J (J+1)A  +  (-1)^{J+1/2} (J+1/2)  a\ ; \label{Energies} \\
\end{align}
where %$\hbar$ is Planck's reduced constant and 
$I$ is the---constant---moment of inertia of the rotor. The intrinsic quadrupole moment, $Q_0$, proportional to $\beta$, is extracted from spectroscopic quadrupole moments, $Q_{\text{spec}}$, and reduced transition probabilities, $B(E2)$, from an initial state with $J_i$ to a final one with $J_f$ \cite{Bohr_Mottelson}:
\begin{align}
     Q_{0,s}&=\frac{(J+1)(2J+3)}{3K^2-J(J+1)}\,Q_{\text{spec}}\ ,\ K\neq1\ , \label{eq:Qspec} \\
    Q_{0,t}&=\pm \sqrt{\frac{16\pi \,B(E2;J_i\rightarrow J_f)}{5\vert \langle J_i K 2 0 \vert J_f K \rangle \vert^{2} }}\ ,\ K\neq\tfrac{1}{2},\ 1\ , \label{eq:BE2} 
\end{align}
where $K$ is the third component of $J$ in the intrinsic reference, and $\langle J_i K 2 0 \vert J_f K \rangle $ is a Clebsch-Gordan coefficient. However, the perfect rotor assumption, $Q_{0,s}\approx Q_{0,t}$, fails in triaxial nuclei, such as those with maximal triaxiality $\gamma=30\degree$, where $Q_{\text{spec}}$ vanishes \cite{Davydov:1958zz}. Indeed, previous studies have highlighted the prevalence of triaxial states across the nuclear chart~\cite{poves2020limits,Otsuka:2023yts}.

The most robust way to characterize the deformation of a nuclear state from electromagnetic properties is through the shape invariants, $Q^n$, which are zero-coupled products of quadrupole operators~\cite{Kumar:1972zza,cline1985nuclear,Alhassid:2014fca}:
\begin{align}
   Q^2=&\ \sqrt{5}\left[Q_2\times Q_2\right]^0 \,, \nonumber \\ 
    Q^3=&\ \sqrt{5}\left[\left[Q_2\times Q_2\right]^2\times Q_2\right]^0 \,, \nonumber \\ 
    Q^4=&\ (Q^2)^2\nonumber \\
    Q^5=&\ Q^2Q^3\,,\nonumber \\
    Q^6=&\ (Q^3)^2\,,
    %Q^5=&\ {5}\left[\left[Q_2\times Q_2\right]^0 \times\left[\left[Q_2\times Q_2\right]^2\times Q_2\right]^0\right]^0  \ , \\ \nonumber
    %Q^6=&\  5\left[ \left[\left[Q_2\times Q_2\right]^2 \times Q_2\right]^0 \times \left[\left[Q_2\times Q_2\right]^2 \times Q_2\right]^0  \right]^0\ . \nonumber
    %\left[\left[E2\times E2\right]_0 \left[\left[E2\times E2\right]_2\times E2\right]_0\right]_0 =&-%\sqrt{\frac{2}{175}}Q^5\text{cos}(3\gamma), \\
    %\left[ \left[E2\times E2\right]_0 \left[E2\times E2\right]_0 \left[E2\times E2\right]_0 %\right]_0 =&\frac{1}{5\sqrt{5}}Q^6, \\
    %\left[ \left[\left[E2\times E2\right]_2 \times E2\right]_0 \left[\left[E2\times E2\right]_2 %\times E2\right]_0  \right]_0=&\frac{2}{35}Q^6\text{cos}^2(3\gamma).
\end{align}
where $Q_2$ is the mass quadrupole operator:
\begin{align}
    Q_2=\sum_{i=1}^{A}m_{\text{eff}}\,r_i^2Y_{20}(\theta_i,\phi_i) \,,
\end{align}
with $r$ the radial coordinate and the spherical harmonic $Y_{20}$. Here we consider an effective mass $m_{\text{eff}}=2.0$ for neutrons and protons because we perform calculations in a valence space. By construction, shape invariants are rotationally invariant, and their expectation values are identical in both the intrinsic and laboratory frames.  The expectation values of the $Q^2$ and $Q^3$ shape invariants can be mapped in the rigid rotor model to the standard deformation parameters $\beta$ and $\gamma$~\cite{poves2020limits}:
\begin{align}
        \beta&=\frac{4\pi}{3A }\frac{\sqrt{\langle Q^2\rangle}}{R_0^2}\ \label{eq:beta}, \\
        \text{cos}(3\gamma)&=-\sqrt{\frac{7}{2}}\frac{\langle Q^3 \rangle}{\langle Q^2 \rangle^{3/2}} \label{eq:gamma} \ ,
\end{align}
where $A$ is the mass number and $R_0=1.2A^{1/3}$ fm is the nuclear radius. The second-order invariant is related to the intrinsic quadrupole moment~\cite{poves2020limits}:
\begin{align}
    Q_0=\sqrt{\frac{16\pi}{5}\langle Q^2 \rangle}\ .
    \label{eq:Q0}
\end{align}
One can therefore obtain $\beta$ from experimental data by combining Eqs.~\eqref{eq:Qspec} and~\eqref{eq:BE2} with Eq.~\eqref{eq:beta}.

In addition, an often neglected aspect of nuclear shapes is the fluctuation of the deformation parameters. The expectation values of $Q^4$ and $Q^6$ define the dispersions of the $Q^2$ and $Q^3$ distributions~\cite{poves2020limits},
\begin{align}
\sigma\langle Q^2\rangle&=\sqrt{\langle Q^4\rangle-\langle Q^2\rangle^2}\, , \label{eq:disp_Q2} \\
\sigma\langle Q^3\rangle&=\sqrt{\langle Q^6\rangle-\langle Q^3\rangle^2}\, , \label{eq:disp_Q3}
\end{align}
and $\langle Q^5\rangle$ defines their relative covariance,
\begin{align}
\delta_{\rm CV}=\frac{\langle Q^5\rangle-\langle Q^2\rangle\langle Q^3\rangle}{\langle Q^2\rangle\langle Q^3\rangle}\, . \label{eq:dcv}
\end{align}
To first order in the dispersions, those of the deformation parameters are then,
\begin{align}
\frac{\Delta\beta}{\beta}&=\frac{1}{2}\,\frac{\sigma\langle Q^2\rangle}{\langle Q^2\rangle}\, , \label{eq:dbeta}\\
\Delta\gamma&=\vert\gamma_+-\gamma_-\vert\, , \label{eq:dgamma}
\end{align}
with
\begin{align}
\gamma_\pm&=\frac{1}{3}\arccos\left[\cos(3\gamma)\pm\sigma_{\cos(3\gamma)}\right]\, , \label{eq:gpm}\\
\frac{\sigma^2_{\cos(3\gamma)}}{\cos^2(3\gamma)}&=\frac{\sigma^2\langle Q^3\rangle}{\langle Q^3\rangle^2}+\frac{9}{4}\,\frac{\sigma^2\langle Q^2\rangle}{\langle Q^2\rangle^2}-3\,\delta_{\rm CV}\, . \label{eq:sigma_cos}
\end{align}
%where the argument of the $\arccos$ is restricted to $[-1,1]$.
We note that the fundamental quantities are the invariants $\langle Q^n\rangle$. The parameters $\beta$ and $\cos(3\gamma)$ are nonlinear functions of them. In fact, Eqs.~\eqref{eq:dbeta}--\eqref{eq:sigma_cos} follow from a first-order propagation of the fluctuations, which is only reliable if the relative dispersions are small. For instance, a symmetric gaussian distribution of $Q^2$ translates into an asymmetric distribution of $\beta$, with its maximum above $\beta$ and a tail towards small deformations. The parameter $\gamma$ is even more sensitive: $\cos(3\gamma)$ is bounded to $[-1,1]$, and  near-axial shapes---$\cos(3\gamma)\approx\pm1$---translate small changes of the invariants into large changes of $\gamma$. When $\sigma\langle Q^3\rangle/\vert\langle Q^3\rangle\vert\gtrsim1$, or when $\cos(3\gamma)$ obtained from the invariants through Eq.~\eqref{eq:gamma} falls outside $[-1,1]$, $\gamma$ is not well defined.

In this article, we present a novel method to  compute the $Q^2$ to $Q^6$ shape invariants for a general nuclear state with any angular momentum, including half-integer values corresponding to odd-mass nuclei. This extends the derivations in Ref.~\cite{poves2020limits}, focused only on $J_i^{\pi}=0^+$ states, where $\pi$ is the parity. Our new development allows us to study the shapes of various states within the same band, complementing the usual assignment based on electromagnetic transitions with an analysis of the band members' shape parameters, including their dispersion. Indeed, for the nuclei considered in this work, we confirm that $\beta$ and $\gamma$ fluctuations are sizable, supporting the suggestion in Ref.~\cite{poves2020limits} that most nuclei are considerably $\beta$ and $\gamma$ soft. 

The remainder of this work is organized as follows. In Sec.~\ref{Sec:Shape_invariants_SR}, we generalize the sum-rule method, introduced in Ref.~\cite{poves2020limits} for $J_i=0$ states, to compute $\langle Q^2\rangle$ to $\langle Q^6\rangle$ for any $J_i$ state. In addition, we present a complementary way to compute $\langle Q^2\rangle$, $\langle Q^4\rangle$ %and the skewness of the $Q^2$ distribution 
exploiting the properties of the $Q^2$ operator. Section \ref{Sec:Results} presents the main results of the work. First, we compare the evolution of the $\beta$ parameter across the $^{48}$Cr rotational band, extracted from $B(E2)$ and $Q_{\text{spec}}$ data, as well as from $\langle{Q^2}\rangle$ calculations. Then, we discuss the interpretation of $\beta,\gamma$ in odd-mass nuclei, with the example of $^{49}$Cr. We also apply our framework to describe the shape-coexisting bands in $^{40}$Ca, where we compare laboratory frame results with beyond-mean-field calculations based on intrinsic symmetry-breaking states. In Sec.~\ref{Sec:Vibrations}, we analyze the low-lying states of $^{124}$Te, which present a vibrational-like spectrum, as well as the octupole correlations of the $^{40}$Ca ground state. In Sec.~\ref{Sec:Convergence}, we comment on the convergence of the shape invariants calculated as sums of the contributions of intermediate states, the only available option when using experimental data. Finally, Sec.~\ref{Sec:summary} summarizes the main conclusions and provides an outlook for future work.

%\textcolor{red}{Review of the commonly used assumptions to extract deformation from observables. Compare the axial rotor assumption to shape invariants. Comment on the fluctuations of the deformation parameters. Mention the importance of triaxiality and sphericity of doubly-magic nuclei. Stress the importance of exact computation of shape invariants over the intermediate-sum expansion and the parameters extracted from experiments (convergence of $Q^n$).  }

\section{Shape invariants for general nuclear states with any $J$}
\label{Sec:Shape_invariants_SR}

To compute the expectation value of shape invariants, one can rewrite them as sums of products of matrix elements of the quadrupole operator by introducing the closure relation, as described in Ref.~\cite{henderson2020convergence} and detailed in Appendix~\ref{App:intermediate}. These matrix elements are associated with either $B(E2)$s---if they connect two different states---or $Q_{\text{spec}}$---if a single state is involved. This is helpful, because these quantities can be accessed from experimental data, and also calculated from theory. However, the limitation of this approach is the infinite sum of intermediate states: its accuracy is constrained by the convergence of the shape invariants in this expansion. We address this aspect in Sec.~\ref{Sec:Convergence}. Several analyses have followed this framework based on experimental data, {\it e.g.} in $^{42}$Ca \cite{Hadynska-Klek:2016abu,Hadynska-Klek:2018tii}, $^{62-70}$Zn \cite{Zn_invariants}, $^{66}$Zr \cite{66Zr_invariants}, $^{76}$Ge~\cite{Ayangeakaa:2019psv,Ayangeakaa:2023rfa}, $^{76}$Se~\cite{Henderson:2019djd}, and $^{130}$Xe \cite{130Xe_invariants}. Likewise, this formulation has been applied in theoretical studies using the Monte Carlo shell model \cite{Otsuka:2023yts}, the interacting boson model \cite{Werner:2000xz}, or the triaxial projected shell model \cite{Rouoof:2025oqb,Qureshie:2026ios}.

An alternative method, called the sum-rule method, is accessible only through theoretical calculations and exploits the properties of the quadrupole operator. In the framework of the nuclear shell model~\cite{Shellmodel,Brown01,Otsuka19}, one can apply the valence-space axial quadrupole operator, $Q_2$, to the state of interest to create a sum-rule state. This state is not an eigenstate of the Hamiltonian, but contains the full strength of the quadrupole operator in the shell-model configuration space. This method is thoroughly described in Ref.~\cite{poves2020limits} and results in an exact computation of the shape invariants. It has also been used to study nuclear structure for $\beta\beta$ decays~\cite{Castillo:2025wyr} or in in-medium similarity renormalization group calculations~\cite{Porro:2025lhp}, but so far it has only been applied to $J=0$ states. 

\subsection{$Q^2$ Hamiltonian method}\label{sec:Q2H}
A simple way of computing $\langle (Q^2)^k\rangle$ is to build the $Q^2$ operator as a Hamiltonian~\cite{Calvin_SR}. A Lanczos run with this Hamiltonian gives the expectation values of $Q^2$, $Q^4\equiv(Q^2)^2$ and $(Q^2)^3$---not to be confused with $Q^6=(Q^3)^2$. The moments of the $2k$-body operator $(Q^2)^k$ are thus obtained from matrix elements of the two-body operator $Q^2$ in the Lanczos basis. For $\langle Q^2\rangle$ and $\langle Q^4\rangle$ it is sufficient to perform one Lanczos iteration~\cite{Shellmodel} starting from the state of interest, $\vert\Psi_1\rangle=\vert J_i\rangle,$\footnote{Likewise, the $\langle Q^3\rangle$ and $\langle Q^6\rangle$ invariants follow from one Lanczos iteration of the $Q^3$ operator, which contains up to three-body terms, acting on $\vert\Psi_1\rangle$.}
\begin{align}
    &Q^2\vert \Psi_1\rangle=E_{11}\vert\Psi_1\rangle+E_{12}\vert\Psi_2\rangle\, , \\
    &E_{11}=\langle \Psi_1 \vert Q^2 \vert \Psi_1 \rangle,\quad E_{12}=\langle \Psi_2 \vert Q^2 \vert \Psi_1 \rangle=\sigma\langle Q^2\rangle\, ,
\end{align}
so that
\begin{align}
\langle Q^4 \rangle=\langle \Psi_1 \vert Q^2Q^2\vert \Psi_1\rangle=E_{11}^2+E_{12}^2\, ,
\end{align}
since by construction $\langle\Psi_1\vert\Psi_2\rangle=0$. Using Eq.~\eqref{eq:disp_Q2}, the relative dispersion of $Q^2$ is simply,
\begin{align}
    \frac{\sigma \langle Q^2\rangle}{\langle Q^2\rangle}=\frac{\sqrt{\langle Q^4\rangle-\langle Q^2\rangle^2}}{\langle Q^2\rangle}=\frac{E_{12}}{E_{11}}\, .
\end{align}
For instance, for a state belonging to a single SU(3) irreducible representation, $\vert\Psi_1\rangle$ is an eigenstate of $Q^2$, so that $E_{12}=0$ and $\langle Q^4\rangle=\langle Q^2\rangle^2$. We have confirmed that, for $J=0$ states, this method agrees with the product of four one-body matrix elements~\cite{poves2020limits}.

A second Lanczos iteration,
\begin{align}
    Q^2\vert \Psi_2\rangle=E_{12}\vert\Psi_1\rangle+E_{22}\vert\Psi_2\rangle+E_{23}\vert\Psi_3\rangle\, ,
\end{align}
gives the next moment of $Q^2$,
\begin{align}
    \langle (Q^2)^3\rangle=E_{11}^3+2E_{11}E_{12}^2+E_{12}^2E_{22}\, ,
\end{align}
which determines the skewness of the $Q^2$ distribution:
\begin{align}
    \text{skew}(Q^2)=\frac{\langle (Q^2-\langle Q^2 \rangle)^3\rangle}{\sigma^3\langle Q^2\rangle}=\frac{E_{22}-E_{11}}{E_{12}}\, .
\end{align}
The skewness measures the asymmetry: a positive (negative) value indicates a tail towards larger (smaller) values of $Q^2$ and consequently of $\beta$. Nevertheless, in the $\beta-\gamma$ analysis of Sec.~\ref{Sec:Results} we characterize the distributions only by their central values and dispersions, so that the skewness is not included.

%To compute the $\langle Q^4\rangle$ invariant we first build the $Q^2$ operator~\cite{Calvin_SR}.  In Sec.~\ref{Sec:Shape_invariants_Q2}, we calculate the expectation value of a two-body operator as a product of one-body matrix elements. Here, we exploit the same idea to compute the expectation value of the four-body $Q^4$ operator as product of two-body expectation values of $Q^2$. 

\subsection{Doorway method}\label{sec:doorway}

Quadrupole invariants can be written in terms of the matrix elements of the one-body operator $Q_2$ only, namely $B(E2)$s and $Q_{\rm spec}$ involving the state of interest, $\vert J_i\rangle$, and a set of \emph{doorway states}. The latter are generated by applying $Q_2$ successively to  $\vert J_i\rangle$, as introduced in Ref.~\cite{poves2020limits} for $J_i=0$ states. Here we extend the approach to states of any angular momentum.

\begin{figure*}[t]
\centering
\includegraphics[width=\textwidth]{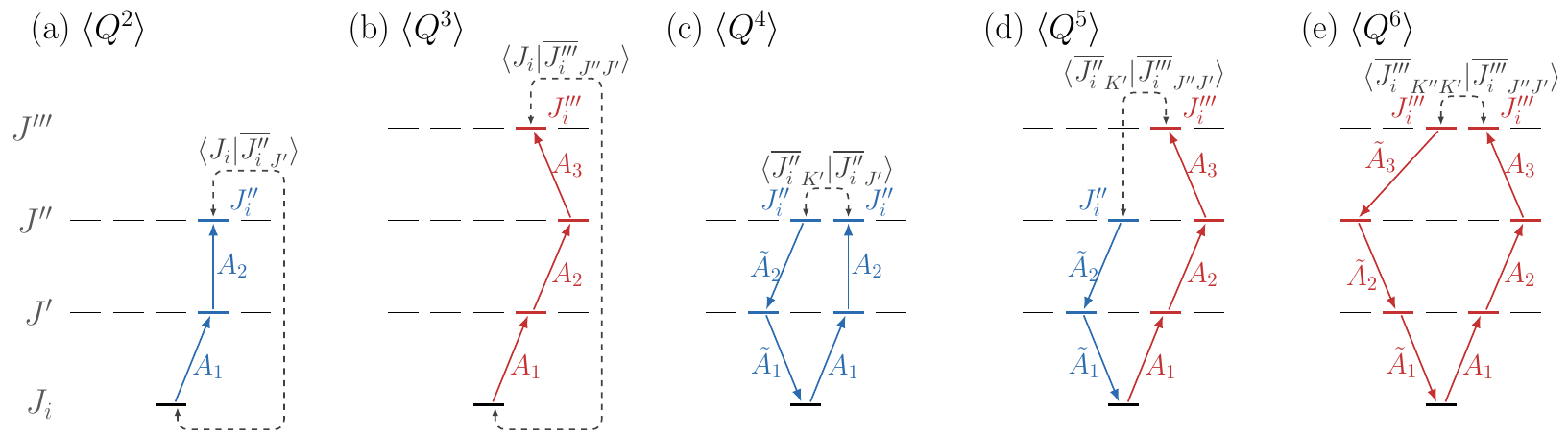}
\caption{\label{fig:doorway}Doorway diagrams for the invariants (a) $\langle Q^2\rangle$, (b) $\langle Q^3\rangle$, (c) $\langle Q^4\rangle$, (d) $\langle Q^5\rangle$ and (e) $\langle Q^6\rangle$. Each row contains the doorways reached after one ($J'$), two ($J''$) or three ($J'''$) applications of $Q_2$ to the initial state $\vert J_i\rangle$. Solid arrows indicate a path, in blue for those of $Q^2\vert J_i\rangle$ and in red for paths of $Q^3\vert J_i\rangle$, pointing upwards with amplitudes $A$ when applied to the ket and downwards with amplitudes $\tilde{A}$ if applied to the bra. Dashed lines represent overlaps between two doorway states, which weight the contributions along each path. The invariants are obtained by summing over all possible paths. For a more detailed explanation of the diagrams, see Appendix~\ref{App:diagrams}.
%: $A_1$, $A_2$, $A_3$ for the path through $J'$ (and $J''$), and $\tilde A_1$, $\tilde A_2$, $\tilde A_3$ for the path through $K'$ (and $K''$), which belongs to the bra. The paths end in doorways with the angular momentum $J_i$ of the initial state, and the dashed lines are the overlaps that weight their contributions: (a) $\langle J_i\vert\overline{J_i''}_{J'}\rangle$ and (b) $\langle J_i\vert\overline{J_i'''}_{J''J'}\rangle$ for the single paths of $Q^2\vert J_i\rangle$ and $Q^3\vert J_i\rangle$, Eqs.~\eqref{eq:Q2psi} and~\eqref{eq:Q3psi}; (c) $\langle\overline{J_i''}_{K'}\vert\overline{J_i''}_{J'}\rangle$, weighting $b_{K'}b_{J'}$ in Eq.~\eqref{eq:Q4}; (d) $\langle\overline{J_i''}_{K'}\vert\overline{J_i'''}_{J''J'}\rangle$, weighting $b_{K'}c_{J'J''}$ in Eq.~\eqref{eq:Q5}; and (e) $\langle\overline{J_i'''}_{K''K'}\vert\overline{J_i'''}_{J''J'}\rangle$, weighting $c_{K'K''}c_{J'J''}$ in Eq.~\eqref{eq:Q6}.
}
\end{figure*}

Applying $Q_2$ to $\vert J_i\rangle$ gives a state with no definite angular momentum. We can decompose it into normalized first-level doorway states $\vert\overline{J'}\rangle$ of good angular momentum $J'$, with $\vert J_i-2\vert\le J'\le J_i+2$:
\begin{equation}
Q_2\vert J_i\rangle=\sum_{J'}\langle J_iM\,20\vert J'M\rangle\hat J_i\hat J'^{-1}A(J_i\to J')\vert\overline{J'}\rangle\, ,
\label{eq:Q20}
\end{equation}
where $\hat J\equiv\sqrt{2J+1}$, $M$ is the projection of $J_i$, and
%, by the Wigner--Eckart theorem, 
each doorway is weighted by the amplitude, 
\begin{align}
A(J_i\to J')=\hat J_i^{-1}\langle \overline{J'}\Vert Q_2\Vert J_i\rangle\, ,
\label{eq:amp_def}
\end{align}
 whose square defines the sum rule:
\begin{align}
\text{SR}(J_i\to J')=A^2(J_i\to J')=B(E2;J_i\to J')\, .
\label{eq:amp}
\end{align}
The amplitude carries the sign of the reduced matrix element, and the sum rule is the $B(E2)$ from $\vert J_i\rangle$ to the doorway $\vert\overline{J'}\rangle$. 

When $Q_2$ is applied multiple times, our notation uses primes to track the number of applications: the action on each $\vert\overline{J'}\rangle$ results in the second-level doorways, $\vert\overline{J''}_{J'}\rangle$, and a third application yields $\vert\overline{J'''}_{J''J'}\rangle$. The subscripts track the previous doorway states, as the procedure generates, except for $J'$, various non-orthogonal doorways with the same angular momentum. Since $Q^2$ and $Q^3$ are scalars, only doorways with the angular momentum of the initial state, $J''=J_i$ or $J'''=J_i$, contribute to $Q^2\vert J_i\rangle$ and $Q^3\vert J_i\rangle$:
\begin{align}
Q^2\vert J_i\rangle&=\sum_{J'}b_{J'}\,\vert\overline{J_i''}_{J'}\rangle\, , \label{eq:Q2psi}\\
Q^3\vert J_i\rangle&=\sum_{J',J''}c_{J'J''}\,\vert\overline{J_i'''}_{J''J'}\rangle\, , \label{eq:Q3psi}
\end{align}
with coefficients derived in Appendix~\ref{App:bc},
\begin{align}
b_{J'}&=(-1)^{J'-J_i}\,\hat J'\hat J_i^{-1}\,A(J_i\to J')\,A(J'\to J_i'')\, ,
\label{eq:b}\\
c_{J'J''}&=\sqrt5\,(-1)^{2J_i}\,\hat J'\hat J''\hat{J}_i^{-1} \begin{Bmatrix}2&2&2\\ J_i&J'&J''\end{Bmatrix} \nonumber\\
&\quad\times A(J_i\to J')\,A(J'\to J'')\,A(J''\to J_i''')\, .
\label{eq:c}
\end{align}

The diagrams in Figs~\ref{fig:doorway}(a) and~\ref{fig:doorway}(b) illustrate several applications of $Q_2$ to $\vert J_i\rangle$, like in Eqs.~\eqref{eq:Q2psi} and~\eqref{eq:Q3psi}. Each upward arrow represents an additional $Q_2$ action. Thus, Fig.~\ref{fig:doorway}(a) draws a path with two applications of $Q_2$, from $J_i\to J'\to J_i''$, while Fig.~\ref{fig:doorway}(b) represents a path with three $Q_2$ actions, from $J_i\to J'\to J''\to J_i'''$. Figures~\ref{fig:doorway}(a) and~\ref{fig:doorway}(b), indicate the amplitudes in Eqs.~\eqref{eq:b}~and~\eqref{eq:c} by $A_1=A(J_i\to J')$, $A_2=A(J'\to J'')$ and $A_3=A(J''\to J''')$, and the paths shown by the arrows correspond to one term in the sums in Eqs.~\eqref{eq:Q2psi} and~\eqref{eq:Q3psi}, which run over all possible intermediate $J'$ and $J''$ values. These include, for integer $J_i\neq0$, odd-$J$ doorways, which carry little $E2$ strength, typically a few percent of $\langle Q^2\rangle$ at low spin. Nevertheless, they are important for $\langle Q^3\rangle$, and can change $\gamma$ appreciably, as discussed in Sec.~\ref{Sec:Convergence}. For $J_i=0$, a single term, or path in Fig.~\ref{fig:doorway}, contributes, recovering the expressions of Ref.~\cite{poves2020limits}. Appendix~\ref{App:diagrams} explains all the elements of Fig.~\ref{fig:doorway} in more detail.

%Writing $s=(-1)^{2J_i}\hat J_i^{-1}$, 
The quadrupole invariants follow from the two vectors in Eqs.~\eqref{eq:Q2psi} and~\eqref{eq:Q3psi}:
\begin{align}
%\langle Q^2\rangle&=\langle J_i\vert Q^2\vert J_i\rangle=s\sum_{J'}b_{J'}\,\langle J_i\vert\overline{J_i''}_{J'}\rangle\, , \label{eq:Q2}\\
\langle Q^2\rangle&=\langle J_i\vert Q^2\vert J_i\rangle=
%\frac{(-1)^{2J_i}}{\sqrt{2J_i+1}}
\sum_{J'}b_{J'}\,\langle J_i\vert\overline{J_i''}_{J'}\rangle\, , \label{eq:Q2}\\
%\langle Q^3\rangle&=\langle J_i\vert Q^3\vert J_i\rangle=\sqrt{5}s\sum_{J',J''}c_{J'J''}\,\langle J_i\vert\overline{J_i'''}_{J''J'}\rangle\, , \label{eq:Q3}\\
\langle Q^3\rangle&=\langle J_i\vert Q^3\vert J_i\rangle 
%\nonumber \\&=%\frac{\sqrt{5}(-1)^{2J_i}}{\sqrt{2J_i+1}}
=\sum_{J',J''}c_{J'J''}\,\langle J_i\vert\overline{J_i'''}_{J''J'}\rangle\, , \label{eq:Q3}\\
%\langle Q^4\rangle&=\Vert Q^2\vert J_i\rangle\Vert^2=s^2\sum_{J',K'}b_{J'}b_{K'}\,\langle\overline{J_i''}_{K'}\vert\overline{J_i''}_{J'}\rangle\, , \label{eq:Q4}\\
\langle Q^4\rangle&=\Vert Q^2\vert J_i\rangle\Vert^2
%\nonumber \\&=\frac{1}{2J_i+1}
=\sum_{J',K'}b_{J'}b_{K'}\,\langle\overline{J_i''}_{K'}\vert\overline{J_i''}_{J'}\rangle\, , \label{eq:Q4}\\
\langle Q^5\rangle&=\langle  J_i \vert Q^2 Q^3\vert J_i\rangle %\nonumber\\
%&=\sqrt{5}s^2\sum_{K'}\sum_{J',J''}b_{K'}c_{J'J''}\,\langle\overline{J_i''}_{K'}\vert\overline{J_i'''}_{J''J'}\rangle\, , \label{eq:Q5}\\
%&=\frac{\sqrt{5}}{2J_i+1}
=\!\!\sum_{K',J',J''}\!\!b_{K'}c_{J'J''}\,\langle\overline{J_i''}_{K'}\vert\overline{J_i'''}_{J''J'}\rangle\, , \label{eq:Q5}\\
\langle Q^6\rangle&=\Vert Q^3\vert J_i\rangle\Vert^2 \nonumber\\
%&=5s^2\sum_{J',J''}\sum_{K',K''}c_{J'J''}c_{K'K''}\,\langle\overline{J_i'''}_{K''K'}\vert\overline{J_i'''}_{J''J'}\rangle\, . 
&=%\frac{5}{2J_i+1}\!
\sum_{J',J'',K',K''}c_{J'J''}c_{K'K''}\,\langle\overline{J_i'''}_{K''K'}\vert\overline{J_i'''}_{J''J'}\rangle\, . 
\label{eq:Q6}
\end{align}
Figures~\ref{fig:doorway}(a) and~\ref{fig:doorway}(b) indicate that the invariants $\langle Q^2\rangle$ and $\langle Q^3\rangle$ are the overlaps of the initial state with the vectors~\eqref{eq:Q2psi} and~\eqref{eq:Q3psi}. In turn, Figs.~\ref{fig:doorway}(c)--\ref{fig:doorway}(e) illustrate that $\langle Q^4\rangle$ and $\langle Q^6\rangle$ are the vectors' norms, while $\langle Q^5\rangle$ is their overlap. The amplitudes at the same doorway level, such as $A_1$ and $\tilde{A}_1$, differ because they generally involve different doorways, $J'$. The calculation of invariants thus requires only $B(E2)$ amplitudes along the paths and the overlaps between doorways with angular momentum $J_i$. The final result is given by the sum over all possible paths like the ones indicated by arrows in Figs.~\ref{fig:doorway}(a)--\ref{fig:doorway}(e).

To obtain $\beta$ and $\gamma$, it is sufficient to calculate $\langle Q^2\rangle$ and $\langle Q^3\rangle$. Their expressions can be simplified to just one application of $Q_2$ to $\vert J_i\rangle$. For instance, $\langle Q^2\rangle$ is the total $E2$ sum rule of $\vert J_i\rangle$:
\begin{align}
\langle Q^2\rangle=\sum_{J'}\text{SR}(J_i\to J')\, , \label{eq:Q2_SR}
\end{align}
as derived in Appendix~\ref{App:alternative}.
Likewise, $\langle Q^3\rangle$ can be written in terms of the first-level doorways only,
\begin{align}
\langle Q^3\rangle=&\ \sqrt5\,(-1)^{2J_i}\hat J_i^{-1}\sum_{J',K'}\hat J'\hat K'\sixJ{2}{2}{2}{J_i}{J'}{K'}\nonumber\\
&\times A(J_i\to J')\,A(J'\to K')\,A(K'\to J_i)\, , \label{eq:Q3_onestep}
\end{align}
where the middle amplitude $A(J'\to K')$ connects two first-level doorways and, for $K'=J'$, is given by the spectroscopic quadrupole moment of the doorway $\vert\overline{J'}\rangle$. Appendix~\ref{App:alternative} gives the details of these alternative routes, which also apply to $\langle Q^5\rangle$.

%The invariant $\langle Q^2\rangle$ is thus the total $E2$ sum rule of $\vert J_i\rangle$. 
%Equivalently, $\langle Q^3\rangle$ can be written as $\sum_{J',J''}$ of products of three reduced matrix elements, $\langle J_i\Vert Q\Vert \overline{J''}\rangle\langle \overline{J''}\Vert Q\Vert \overline{J'}\rangle\langle \overline{J'}\Vert Q\Vert J_i\rangle$. The middle factor connects two doorways and, for $J'=J''$, is the spectroscopic quadrupole moment of the doorway $\vert\overline{J'}\rangle$.

\section{Evolution of shape invariants across rotational bands}
\label{Sec:Results}
The interpretation of a rotational band relies on a permanently deformed shape in the intrinsic frame of reference of the nucleus. This manifests in the laboratory frame as a sequence of levels with excitation energies proportional to $J(J+1)$, as well as strong $B(E2)$s between band states and quadrupole moments for these states that satisfy $Q_{0,s}\approx Q_{0,t}$ in Eqs.~\eqref{eq:Qspec} and~\eqref{eq:BE2}. The key is that all these states correspond to projections of the same intrinsic state. Thus, we inspect how shape invariants evolve across a band, and whether the common intrinsic state assumption for different $J$ members of the band holds.

We compute the exact shape invariants of different nuclei within the nuclear shell model using the ANTOINE code \cite{Shellmodel}. In this work, we investigate $^{48}$Cr and the odd-mass $^{49}$Cr in the $pf$ shell ($0f_{7/2},1p_{3/2},0f_{5/2},1p_{1/2}$ single-nucleon orbitals), using the KB3 interaction~\cite{Poves:1981zz}, $^{40}$Ca within the $sd$-$pf$ ($0d_{5/2},1s_{1/2},0d_{3/2}+pf$) valence space using the SDPF.40Ca interaction~\cite{Ca40}, and $^{124}$Te within the $0g_{7/2},1d_{5/2},2s_{1/2},1d_{3/2},0h_{11/2}$ valence space using the GCN5082 interaction~\cite{Caurier:2007wq}.

\subsection{Even-even nucleus: $^{48}$Cr yrast band}

We study $^{48}$Cr yrast states since this nucleus is known to be a well-deformed rotor that presents backbending at $J=10$ \cite{BRANDOLINI1998387}, and has been well described in previous mean-field and shell-model studies~\cite{Caurier:1994zz,48Cr_PRL,Herrera:2016men}. 

\begin{figure}[t]
    \centering
    \includegraphics[width=1.0\linewidth]{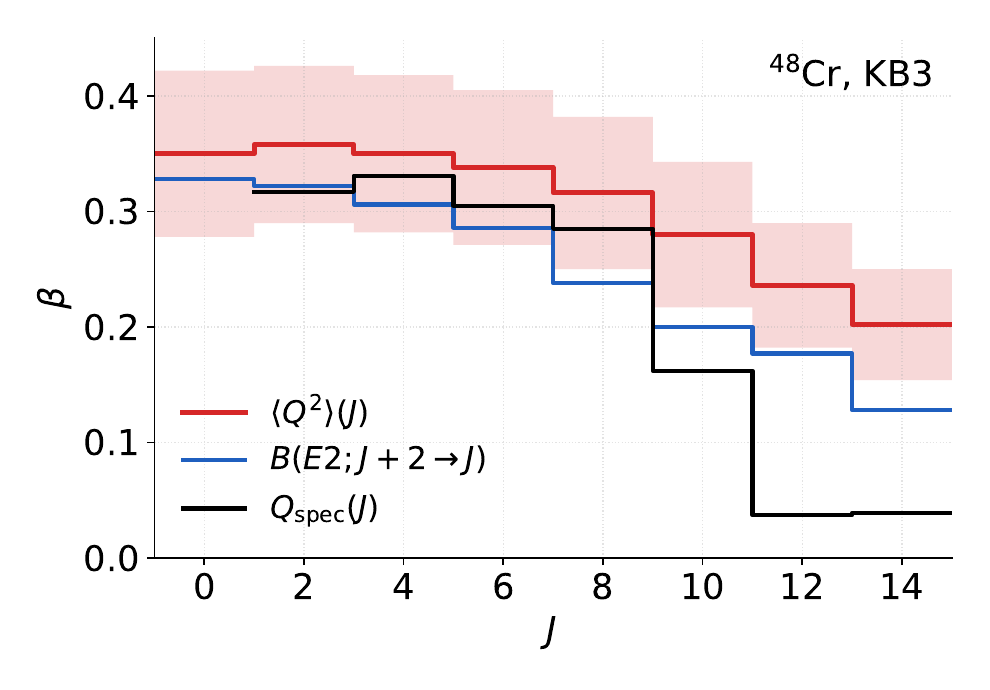}
    \caption{Evolution of $\beta$ for yrast states in $^{48}$Cr for the KB3 interaction, obtained from the calculated $Q_{\text{spec}}$ (black) and $B(E2)$ (blue) values and the $\langle Q^2\rangle$ invariants (red), with dispersions extracted from $\langle Q^4\rangle$.}
    \label{Fig:Backbending_48Cr}
\end{figure}

Figure~\ref{Fig:Backbending_48Cr} compares, for the $^{48}$Cr yrast states from $J=0$ to $J=14$, the deformation parameter $\beta$ obtained with Eq.~\eqref{eq:beta} using calculated $Q_{\text{spec}}$ (black) and $B(E2)$ (blue) values as well as from the $\langle Q^2\rangle$ shape invariants (red). Figure~\ref{Fig:Backbending_48Cr} highlights that the deformation extracted from $Q_{\text{spec}}$ and $B(E2)$ data is practically equal up to $J=8$ and amounts to 90\% to 80\% of the $\beta$ value extracted from $\langle Q^2\rangle$. Then, at backbending, for $J=10$ and $J=12$ there is a quick drop of the $\beta$ value obtained from $Q_{\text{spec}}$, whereas the parameters obtained from $B(E2)$ values and $\langle Q^2\rangle$ decrease more gradually. The $\beta$ values from $B(E2)$s and $\langle Q^2\rangle$ follow each other closely up to the highest $J$ considered. Figure~\ref{Fig:Backbending_48Cr} also indicates that the dispersion, $\Delta\beta$, calculated with Eq.~\eqref{eq:dbeta}, remains nearly constant across the band, and amounts to about $20\%$ of the value of $\beta$. In sum, the shape invariant $\langle Q^2\rangle$ is fully consistent with previous analyses associating the yrast states of $^{48}$Cr with a well-defined rotational band.

\begin{figure}[t]
    \centering
    \includegraphics[width=0.8\linewidth]{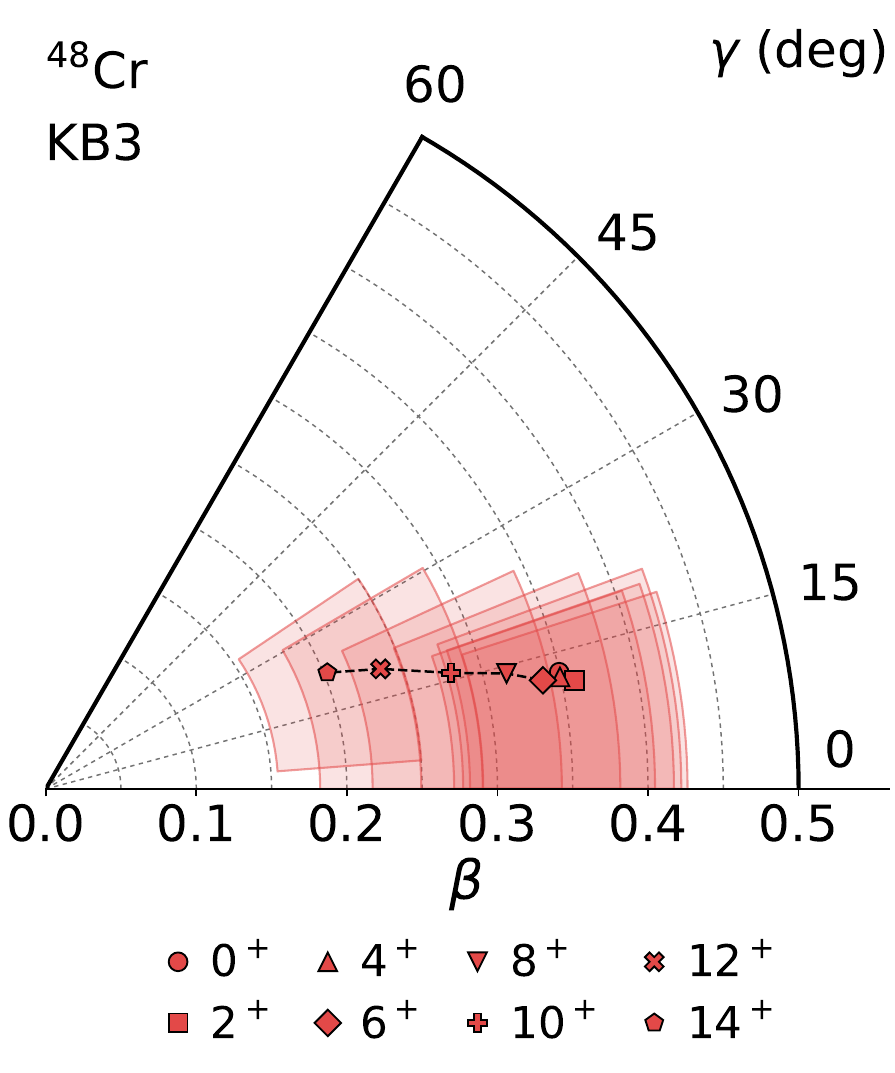}
    \caption{Parameters $\beta$ and $\gamma$, with their dispersion, calculated from the shape invariants for the yrast states in $^{48}$Cr. The symbols give the central $\beta,\gamma$ values, and the shaded areas their uncertainty, $\beta\pm\Delta\beta$ and $\gamma_+\le\gamma\le\gamma_-$, Eqs.~\eqref{eq:dbeta}--\eqref{eq:sigma_cos}. Results for the KB3 interaction. } 
    \label{Fig:Gamma_48Cr}
\end{figure}

Figure~\ref{Fig:Gamma_48Cr} shows the different deformation parameters and their dispersion in the $\beta-\gamma$ plane for $^{48}$Cr, obtained using the calculated shape invariants for the $J=0$ to $J=14$ yrast states. The $\beta$ values and their dispersion indicate that the band is well defined up to $J=6$, with all states sharing a common prolate deformation $\beta\simeq0.35$. Nonetheless, $\beta$ starts to change noticeably from $J=10$, with $J=8$ being a transition state, a feature of the band's backbending. Then, $\beta$ decreases to $\beta\simeq0.20$ for $J=14$, which is about 60\% of the ground-state value. 

Regarding $\gamma$, the low-lying band members share a moderately triaxial deformation, with $\gamma\simeq12\degree$, up to the $J=8$ state. At backbending, $\gamma$ slowly shifts towards more triaxiality from $J=10$ ($\gamma\simeq16\degree$)  to $J=14$ ($\gamma\simeq22\degree$). The $\gamma$ range coming from the fluctuations of $\cos(3\gamma)$ ranges from $20\degree$ to $30\degree$ in the backbending regime. Overall, our shape invariant analysis supports that the rotational-band states correspond to a common distribution of deformation parameters, rather than single $\beta$ and $\gamma$ values. 

\subsection{Odd-mass nucleus: $^{49}$Cr yrast band}

%\textcolor{red}{
%If we decide to include them, I would suggest the ${48\pm1}$Cr to compare it with $^{48}$Cr+1 particle or hole. It would be also interesting to analyze a $K=1/2$ band as the one of $^{19}$Ne.}

\begin{figure}[t]
\includegraphics[width=0.8\linewidth]{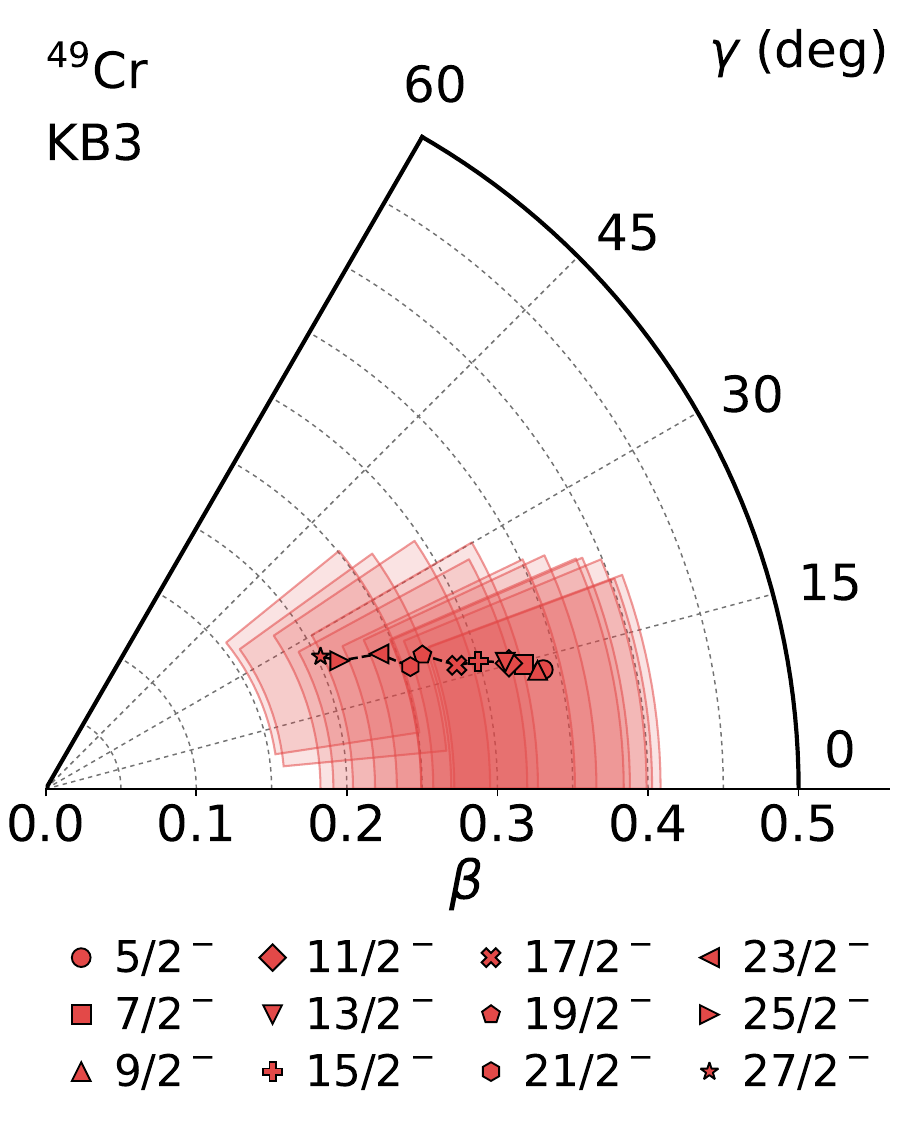}
\centering
\caption{Same as Fig.~\ref{Fig:Gamma_48Cr}, but for the yrast states of the odd-mass $^{49}$Cr.}
\label{Odd_Cr}
\end{figure}

In addition, we study the shape invariants for rotational-band states in odd-mass nuclei.  We choose the neighbor of $^{48}$Cr, odd-mass $^{49}$Cr, to study the effect of adding a neutron to an even-even system. The rotational properties of this nucleus have been studied in detail within the shell-model framework in Ref.~\cite{Martinez-Pinedo:1996vfd}, compared to experimental measurements~\cite{47_49_Cr,49Cr_exp}. Figure~\ref{Odd_Cr} shows the $\beta$ and $\gamma$ values, with their dispersion, calculated from shape invariants for the yrast states of $^{49}$Cr up to $J^{\pi}=27/2^-$.

The $^{49}$Cr nucleus presents a rotational band built on top of the $J^\pi=5/2^-$ ground state. Figure~\ref{Odd_Cr} illustrates that the $J=5/2$--$11/2$ band members all feature essentially the same $\beta$ and $\gamma$ central values, $\beta\simeq0.33$ and $\gamma\simeq14\degree$, especially considering the $\sim20\%$ dispersion in $\beta$, which is comparable to the $^{48}$Cr yrast band. The band then evolves smoothly up to $J=17/2$, with a slow weakening of $\beta$, down to $\beta\simeq0.29$, and a mild shift towards more triaxial values, $\gamma\simeq17\degree$. Beyond $J=17/2$, the deformation parameters start drifting faster, reaching $\beta\simeq0.20$ and $\gamma\simeq26\degree$ at $J=27/2$, due to the backbending of the band. This is consistent with the $^{48}$Cr yrast band, where the backbending effects appear from $J=8$, so that in both nuclei the common intrinsic shape is lost at a similar angular momentum. 
Overall, our shape invariants calculations confirm that the members of previously assigned rotational bands in odd-mass nuclei share a common intrinsic shape and that $^{49}$Cr is essentially a neutron coupled to a $^{48}$Cr rotor. 

% \begin{figure}[]
%     \centering
%     \includegraphics[width=0.5\linewidth]{49Cr_invariants_J_exact.pdf}
%     \caption{Band evolution of $^{49}$Cr in the $(\beta,\gamma)$ plane with $\beta$ fluctuations.} 
%     \label{Fig:Gamma_48Cr}
% \end{figure}

\subsection{Shape coexistence in $^{40}$Ca}\label{sec:Ca40}

We also analyze $^{40}$Ca, a well-studied nucleus \cite{40Ca_2001_exp,40Ca_2003_exp} whose spectroscopy the shell model describes very well~\cite{Ca40}. $^{40}$Ca is particularly interesting due to the coexistence of three different structures. These are usually assigned as a spherical ground state, a normal-deformed prolate rotational band, and a superdeformed prolate band. 

\begin{figure}[t]
    \centering
    \includegraphics[width=0.8\linewidth,page=1]{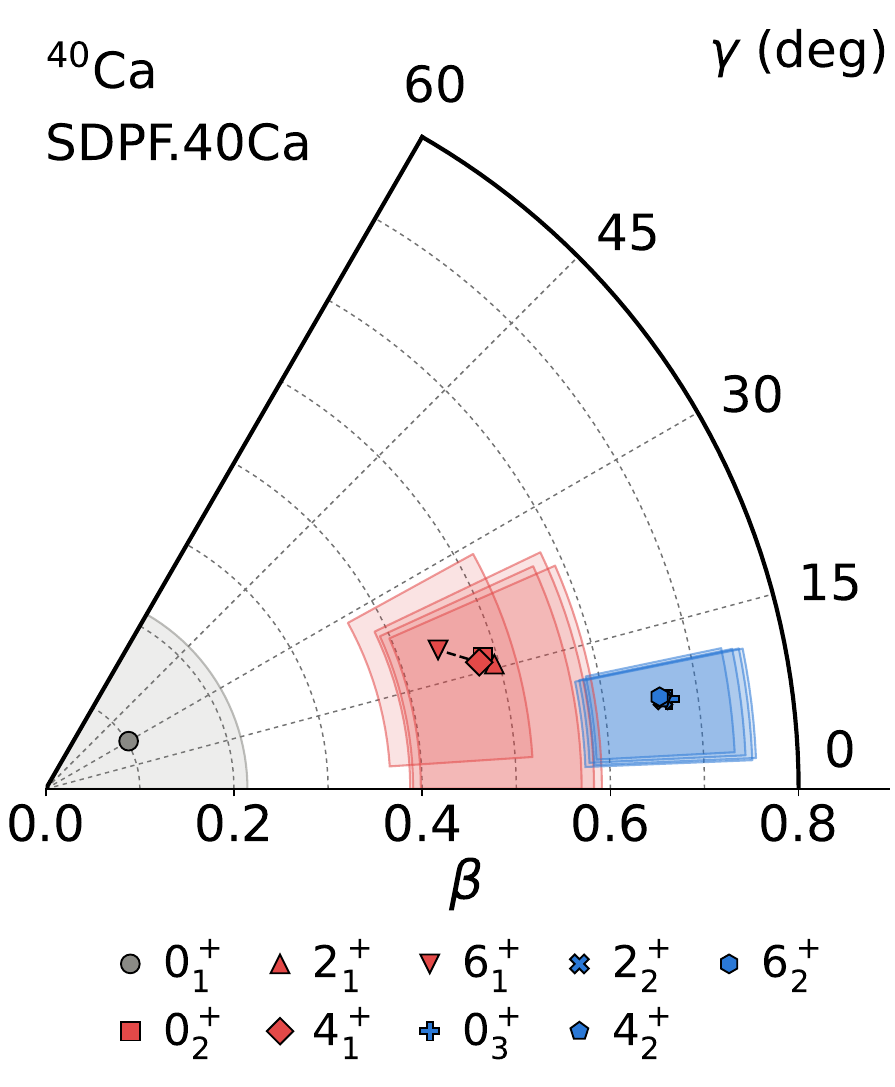}
    \caption{
    $\beta$ and $\gamma$, with their dispersion, for the ground state (grey) and the $0^+$, $2^+$, $4^+$ and $6^+$ states of the deformed (red) and superdeformed (blue) bands in $^{40}$Ca, calculated from the shape invariants. The symbols give the central $\beta,\gamma$ values, and the shaded areas their uncertainty, as in Fig.~\ref{Fig:Gamma_48Cr}. For the ground state, $\gamma$ is undefined and placed at $\gamma=30\degree$ with the entire sextant as range. Results for the SDPF.40Ca interaction.  }
    \label{Fig:Ca40_structures_invariants}
\end{figure}

Figure~\ref{Fig:Ca40_structures_invariants} shows the shape invariants of the ground state and low-lying states in $^{40}$Ca that are considered to belong to a rotational band. First, the ground state (shown in grey) presents a central value of $\beta\simeq0.1$, which deviates slightly from perfect sphericity ($\beta=0$). More importantly, the dispersion of $\beta$ is large, as Fig.~\ref{Fig:Ca40_structures_invariants} shows: this parameter can reach up to $\beta\simeq0.2$, a value that could be associated with a deformed nucleus. The central $\gamma$ value obtained from shape invariants is undefined, as we obtain $\text{cos}(3\gamma)>1$, and we represent it as $\gamma=30\degree$ for convenience. This choice is, however, not relevant, since with its dispersion $\gamma$ encompasses the entire sextant. These results are consistent with the analysis in Ref.~\cite{poves2020limits}, which concluded that no shape can be assigned to doubly-magic nuclei. Indeed, shape invariants reflect the structure of the shell-model ground state in terms of $sd-pf$ particle-hole ($n$p-$n$h) components~\cite{Ca40}. The ground state contains only 65\% spherical 0p-0h contributions, while the rest, 30\% 2p-2h and 5\% of 4p-4h terms, corresponds to deformed shapes. The latter contributions explain the central value of $\beta$ and the large dispersion in $\beta$ and $\gamma$. 

\begin{figure}[t]

\includegraphics[width=0.8\linewidth]{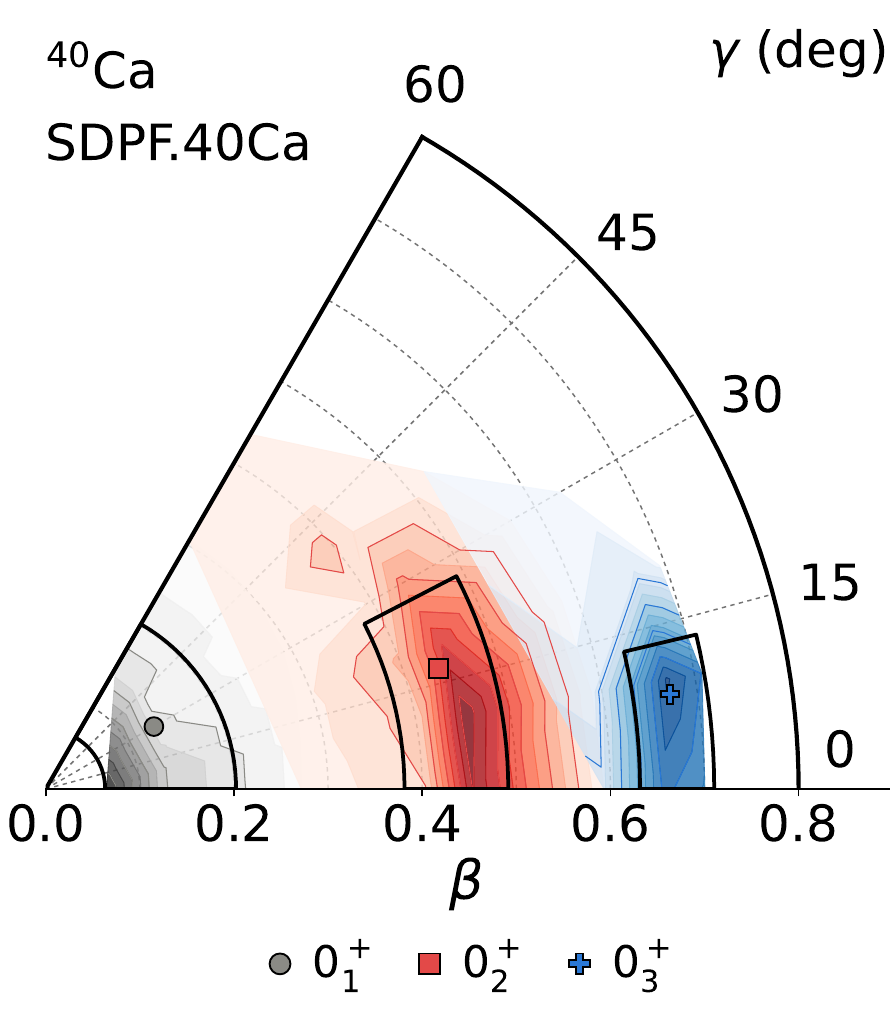}
\centering
%\caption{Collective wfs for J=$0^{+}_1$.}

\caption{Collective wavefunctions (see text) of the spherical ($0^+_1$, grey) and normal deformed ($0^+_2$, red), and superdeformed ($0^+_3$, blue) bandhead states in $^{40}$Ca, calculated with the PGCM for the SDPF.40Ca interaction. Each HFB state is placed at the $\beta$ value obtained from its $\sqrt{\langle Q^2\rangle}$. The black areas indicate $\beta\pm\Delta\beta$ and $\gamma_+\le\gamma\le\gamma_-$ from the moments of the collective wavefunctions (see Table~\ref{tab:pgcm_invariants}), and the symbols their central values.}
\label{Fig:PGCM_results}
\end{figure}

% \begin{figure}[t]
%     \centering
%     \includegraphics[width=0.8\linewidth,page=1]{40Ca_invariants_J.pdf}
%     \caption{We plot the central $(\beta,\gamma)$ point for the interesting states $0^+,2^+,4^+$ states of $^{40}$Ca and $\pm$1$\sigma$ fluctuations of each deformation parameter. The shape invariants are calculated from the intermediate-state expansion method. }
%     \label{Ca40_structures_invariants}
% \end{figure}

The first four states in the normal deformed band in $^{40}$Ca are indicated in red in Fig.~\ref{Fig:Ca40_structures_invariants}. 
The $0^+$ bandhead presents a deformation of $\beta\simeq0.5$ and $\gamma\simeq17\degree$, which is consistent with the deformation of the other states in this band up to $J=4$, considering their dispersions. However, the $J=6$ state starts to drift towards smaller $\beta$ and more triaxial $\gamma$. The $\beta$ and $\gamma$ dispersions are nearly constant, about $\Delta\beta/\beta\sim20\%$ and $\Delta\gamma\simeq25\degree$ across the band. The triaxiality of these states is due to the dominant $4$p-$4$h configurations, which mix different Slater determinants.

Figure~\ref{Fig:Ca40_structures_invariants} also highlights in blue the four lowest-lying states of the $^{40}$Ca superdeformed band. The bandhead is largely deformed, $\beta\simeq0.67$, and presents a modest triaxiality, $\gamma\simeq8\degree$, which is due to the dominant 8p-8h configurations. All band members feature consistent $\beta$ and $\gamma$ values, with reduced dispersions, $\Delta\beta/\beta\approx12\%$ and $\Delta \gamma\approx 9\degree$. In all, our shape invariant analysis fully confirms the interpretation of the states in Fig.~\ref{Fig:Ca40_structures_invariants} as corresponding to a deformed or a superdeformed band.

Finally, we connect to the usual intrinsic frame description of the deformation parameters by using the projected generator coordinate method (PGCM) \cite{taurus,Taurus2} to calculate $^{40}$Ca using the same Hamiltonian and model space. The PGCM is an approximate, variational many-body method that allows one to visualize the wavefunction in terms of intrinsic states in the $\beta-\gamma$ plane. We consider a set of quadrupole-constrained Hartree-Fock-Bogoliubov (HFB) states as our many-body basis, and project to good neutron and proton numbers and total angular momentum to restore the symmetries broken at the mean-field level. Finally, we obtain the ground and excited states of $^{40}$Ca by mixing the restored HFB states via the GCM. For details, see Ref.~\cite{frycz2024shell}, where the same method is applied to $^{28}$Si.

\begin{table}[b]
\caption{\label{tab:pgcm_invariants}Deformation parameters of the three lowest $0^+$ states of $^{40}$Ca obtained from the moments of the PGCM collective wavefunctions and from the shape invariants calculated in the nuclear shell model (NSM). Results for the SDPF.40Ca interaction.}
\begin{ruledtabular}
\begin{tabular}{llcccc}
State & & $\beta$ & $\Delta\beta/\beta$ & $\gamma$ & $\gamma_+$--$\gamma_-$ \\
\hline
$0^+_1$ & PGCM & 0.13 & 0.52 & $23\degree$ & $0\degree$--$60\degree$ \\
        & NSM  & 0.10 & 1.11 & --          & $0\degree$--$60\degree$ \\
$0^+_2$ & PGCM & 0.44 & 0.13 & $17\degree$ & $0\degree$--$27\degree$ \\
        & NSM  & 0.49 & 0.20 & $17\degree$ & $0\degree$--$26\degree$ \\
$0^+_3$ & PGCM & 0.67 & 0.06 & $9\degree$  & $0\degree$--$13\degree$ \\
        & NSM  & 0.67 & 0.13 & $8\degree$  & $3\degree$--$11\degree$ \\
\end{tabular}
\end{ruledtabular}
\end{table}

Figure~\ref{Fig:PGCM_results} presents the PGCM  results for the $^{40}$Ca ground state (grey), and the normal-deformed (red) and superdeformed bandheads (blue). 
%In panel a), we show the energy surface of the basis states. The three minima corresponding to the ground ($\beta\simeq0$), normal deformed ($\beta\simeq0.4$), and superdeformed ($\beta\simeq0.6$) states are clear. In panels b)-d) we show  collective wavefuntions, the weights of each HFB basis state to the PGCM wavefunctions, for the spherical (b), ND (c) and SD (d) states. 
%In the top panel, we show the energy surface of the basis states. The three minima corresponding to the ground ($\beta\simeq0$), normal deformed ($\beta\simeq0.4$), and superdeformed ($\beta\simeq0.6$) states are clear. In the bottom panel, 
The figure shows the collective wavefunctions, which are the weights of each HFB basis state to the final PGCM wavefunctions. The colored areas show a remarkable agreement between the deformation parameters obtained from the laboratory-frame shape invariants in Fig.~\ref{Fig:Ca40_structures_invariants} and the intrinsic-frame PGCM results in Fig.~\ref{Fig:PGCM_results}. 
For a more detailed comparison, we assign to each HFB state the $\beta$ obtained from its $\sqrt{\langle Q^2\rangle}$. Then we compute the moments of the deformation parameters weighted by the collective wavefunctions, $\langle\beta^2\rangle$ for $\langle Q^2\rangle$ and $\langle\beta^3\cos(3\gamma)\rangle$ for $\langle Q^3\rangle$, together with the higher moments that define the dispersions, and extract $\beta$, $\gamma$ and their dispersions as in Eqs.~\eqref{eq:beta}--\eqref{eq:sigma_cos}. Table~\ref{tab:pgcm_invariants} summarizes the results.\footnote{We note that, for instance, $\langle Q^2\rangle$ calculated by averaging the basis states with the collective wavefunctions as weights is not equivalent to $\langle Q^2\rangle$ computed from the PGCM wavefunction. This is due to the fact that the HFB states (or their symmetry-restored states) do not form an orthogonal basis.}.
The PGCM $\beta$ agrees with the shell-model value for the superdeformed bandhead and is about 10\% smaller for the normal-deformed one, because smaller deformations keep a sizeable weight. The PGCM values of $\Delta\beta/\beta$ are systematically smaller than the ones obtained with shape invariants, as they do not include quadrupole fluctuations within each HFB state. Regarding triaxiality, $\gamma$ is very well reproduced by the PGCM for both deformed bandheads: $\gamma(0^+_2)=17\degree$ and $\gamma(0^+_3)=9\degree$, compared to $\gamma(0^+_2)=17\degree$ and $\gamma(0^+_3)=8\degree$ from the shape invariants. The $\gamma$ ranges are also similar. We have also performed the same calculations taking $\beta$ from the expectation value of $Q_2$ in the HFB states. The conclusions are the same, but the central $\beta$ values are underestimated by about $15\%$ for the normal-deformed and $6\%$ for the superdeformed bandheads, compared to the ones extracted from $\langle Q^2\rangle$. The relative dispersion of $\beta$ and the range of $\gamma$ are then closer to those of the shell model, partly because the $Q_2$ values compress the region of small deformations.

Overall, the striking consistency between the deformation parameters obtained from the shape invariants and the collective wavefunctions demonstrates that the former reliably capture nuclear deformation, including fluctuations, as encoded into $\beta$ and $\gamma$. Thus, the descriptions provided by the intrinsic and laboratory frames of reference are fully consistent.

% \begin{table}[h]
% \centering
% \caption{Percentage of $n$p-$n$h configuration and energy for the first three $0^+$ states of $^{40}$Ca. The shape invariants are calculated from the sum-rule method.}
% \begin{tabular}{cccccccc} 
% \hline \hline 
%     & 0p-0h & 2p-2h & 4p-4h & 6p-6h & 8p-8h & $E_{\text{th}}$ (MeV) & $E_{\text{exp}}$ (MeV) \\ \hline 
% $0^+_1$ & 65    & 29    & 5     & -     & -     & 0     & 0    \\
% \textcolor{red}{$0^+_2$} & 1     & 1     & 64    & 25    & 9     & 3.49  & 3.35 \\
% \textcolor{violet}{$0^+_3$} & -     & -     & 9     & 4     & 87    & 4.80  & 5.21 \\ \hline  \hline 
% \end{tabular}
% \label{npnh}
% \end{table}

\begin{figure}[t]
    \centering
    \includegraphics[width=1.0\linewidth,page=1]{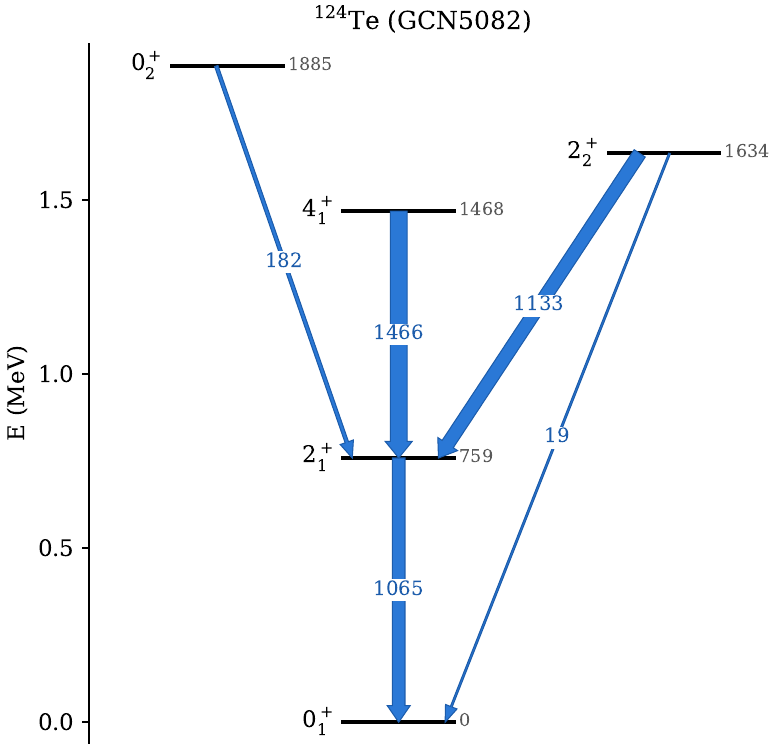}
    \caption{Low-energy spectrum of $^{124}$Te calculated with the GCN5082 interaction. The width of each arrow indicates the strength of the $B(E2)$ transition.}
    \label{Fig:Te124}
\end{figure}

\section{Nuclear vibrations: The invariant view}\label{Sec:Vibrations}
An ideal vibrational nucleus of multipolarity $\lambda$ must have a one-phonon state with quantum numbers $\lambda^{\pi}$ and a multiplet of two-phonon states, $J=0^+, 2^+, \cdots, 2\lambda^+$, at two times the excitation energy of the one-phonon state. The $B(E\lambda)$'s from the two-phonon to the one-phonon state should be twice the $B(E\lambda)$ from the one-phonon to the ground state, etc. However, nature has not given us the gift of such platonic objects, and what we have to deal with are anharmonic vibrators---and there are not that many. In this section, we examine what the multipole invariants can tell us in the $\lambda=2$ and $\lambda=3$ cases. Let us however make it clear from the beginning that for these nuclei an intrinsic frame cannot be defined, thus %our beloved 
the parameters $\beta$ and $\gamma$ are meaningless.

\begin{figure}
    \centering
    \includegraphics[width=0.75\linewidth]{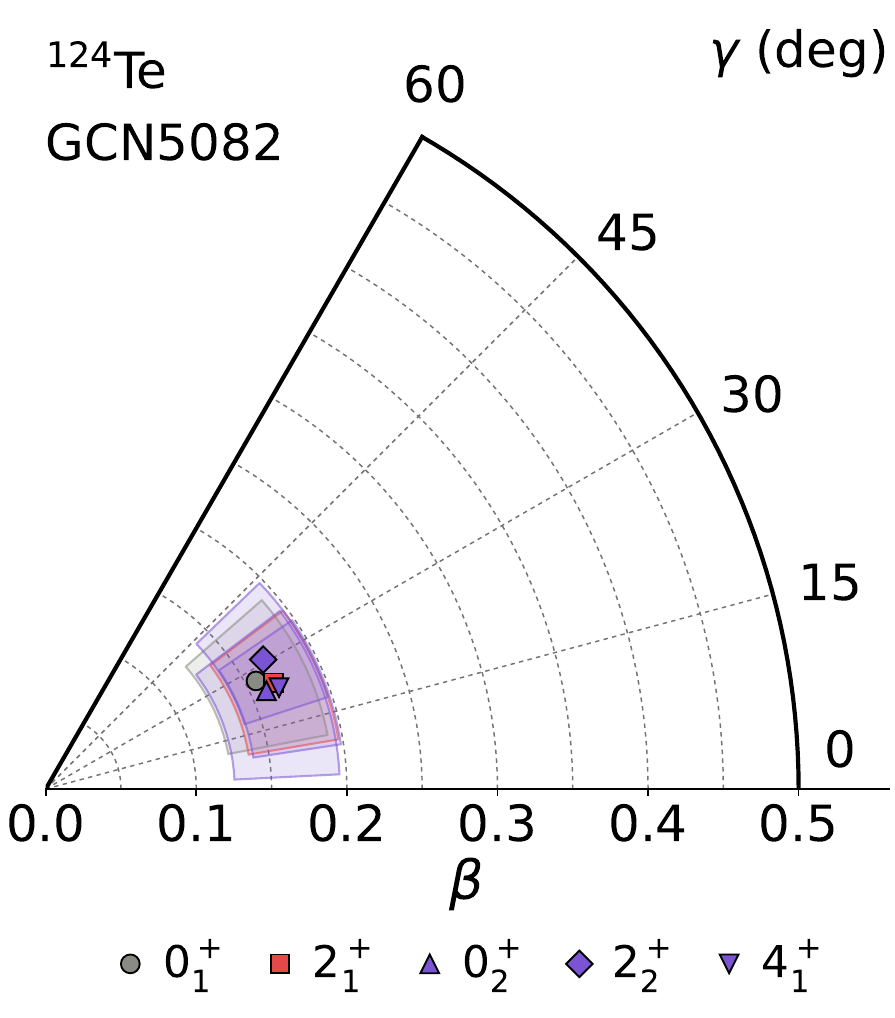}
    \caption{What the shape parameters of the zero-, one- and two-phonon states of $^{124}$Te would look like in the $\beta-\gamma$ sextant if we extracted them blindly from the shape invariants, something that we are not entitled to do.}
    \label{Fig:Te124-beta-gamma}
\end{figure}

\subsection{A few realistic anharmonic vibrators}

The low-lying spectrum of $^{124}$Te is close to that of a vibrational nucleus~\cite{Katakura:2008pjk}: the $2^+_1$ state corresponds to a one-phonon quadrupole excitation, and the nearly degenerate two-phonon triplet $0^+_2$, $2^+_2$, $4^+_1$ lies at about twice its excitation energy. Figure~\ref{Fig:Te124} shows the spectrum obtained for the GCN5082 interaction, whose agreement with experimental data is good enough for our purposes. At the two-phonon level the anharmonicities show up, moderately in the energies and more pronouncedly in the $B(E2)$'s, as shown in Fig.~\ref{Fig:Te124}. For instance, the $B(E2;4^+_1\rightarrow2^+_1)$ and $B(E2;2^+_2\rightarrow2^+_1)$ are only 1.4 and 1.1 times the $B(E2;2^+_1\rightarrow0^+_1)$, respectively, instead of twice as large, as in the ideal vibrator limit. We calculate these transitions with proton and neutron effective electric charges $e_{\pi}=1.6e$ and $e_{\nu}=1.0e$  in the electric quadrupole operator, 
\begin{align}
Q_2^{\text{el}}=\sum_{i=1}^{A}e_i\,r_i^2 Y_{20}(\theta_i,\phi_i) \,.
\end{align}
 
Let us see what the shape invariants tell us. The results below are for the ground state, but all the other states share very similar values:

\begin{itemize}
 \item We take as a reference the value $\langle Q^2_R \rangle$ of a rotor of the same mass with $\beta=0.3$.

 \item Then $\langle Q^2\rangle/\langle Q^2_R\rangle=0.27$ with $\sigma\langle Q^2\rangle/\langle Q^2\rangle=0.4$.

\end{itemize}
Clearly, the quadrupole collectivity is small---as expected---even if its dispersion is palatable. To extract information from $\langle Q^3\rangle$ is less
straightforward: remember that in the case of static deformation, 
this invariant determines the value of the triaxiality parameter $\gamma$. What we find is that $\langle Q^3\rangle $ is nearly vanishing ($-0.36\times10^6\,e^3\,\text{fm}^6$, {\it i.e.} $\cos(3\gamma)=0.15$) with a very large dispersion $\sigma\langle Q^3\rangle=1.75\times10^6\,e^3\,\text{fm}^6$. Both characteristics are present in all the vibrational nuclei we have studied:  $^{128}$Xe, $^{129}$Xe, $^{130}$Xe, and $^{134}$Xe.

Just as an academic exercise, Fig.~\ref{Fig:Te124-beta-gamma} shows the shape parameters of $^{124}$Te extracted blindly from the shape invariants, with $m_{\text{eff}}=e_{\pi}+e_{\nu}=2.6$. %\textcolor{red}{As expected, all states present a small $\beta\simeq0.16$ and $\gamma\approx30\degree$, a consequence of the nearly vanishing $\langle Q^3\rangle$, with large $\gamma$ ranges.} 

\begin{figure*}[t]
    \centering
    \includegraphics[width=\textwidth]{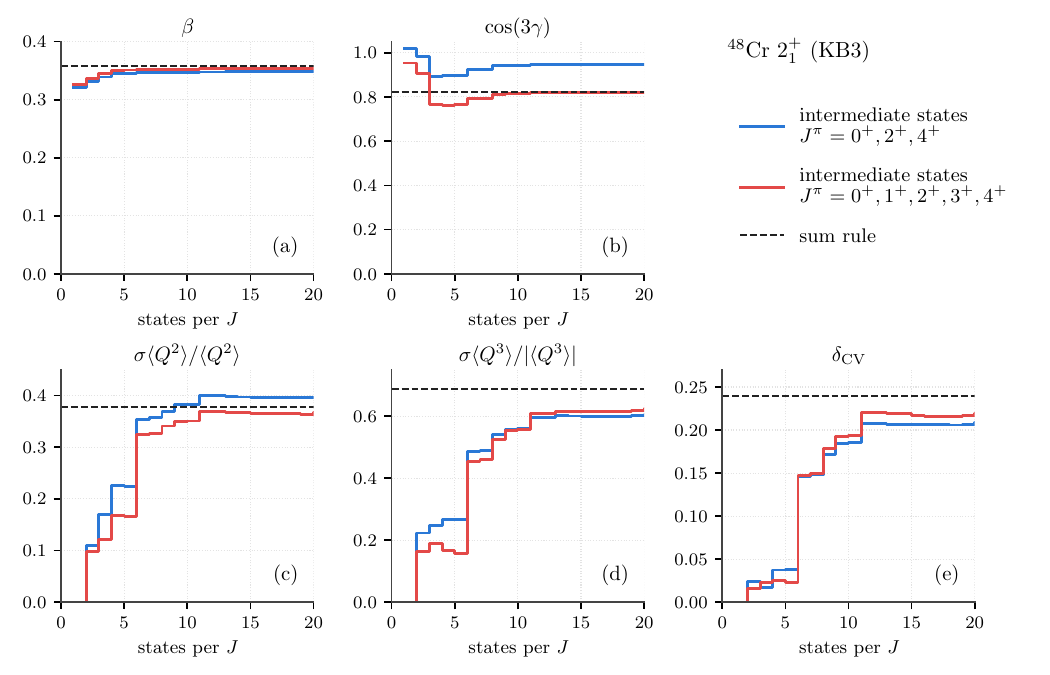}
    \caption{Convergence of (a) $\beta$, (b) $\cos(3\gamma)$, the relative dispersions (c) $\sigma\langle Q^2\rangle/\langle Q^2\rangle$ and (d) $\sigma\langle Q^3\rangle/\vert\langle Q^3\rangle\vert$ and (e) the relative covariance $\delta_{\rm CV}$, for the $^{48}$Cr $2^+_1$ state with the  KB3 interaction. The results are given as a function of the number of intermediate states summed for each angular momentum, comparing the sums with intermediate states $J^\pi=0^+,2^+,4^+$ (blue) and $J^\pi=0^+,1^+,2^+,3^+,4^+$ (red) to the exact sum-rule values (black dashed lines).}
    \label{Fig:Convergence_48Cr_J2}
\end{figure*}

\subsection{Octupole correlations in $^{40}$Ca} %(vibrations?)
We apply the Hamiltonian method described in Sec.~\ref{sec:Q2H} to explore the octupole properties of $^{40}$Ca. We use the same interaction as in Sec.~\ref{sec:Ca40}, but enlarge the valence space to include the $0d_{5/2}$ orbital   {and  allow up to three particles in the $pf$ shell. We have checked that the center-of-mass contamination of the $0^+$ and $3^-$ states is small and similar for both.} We act on the $^{40}$Ca ground state with the Hamiltonian-like operator $Q_3\cdot Q_3=-\sqrt{7}\,[Q_3\times Q_3]^0$ to obtain,

\begin{itemize}

\item $\langle Q_3^2\rangle=9236\,(e_{\pi}+e_{\nu})^2\,\text{fm}^6$,

%\item $\sigma\langle Q_3^2\rangle=3274\,(e_{\pi}+e_{\nu})^2\,\text{fm}^6$

\item $\sigma\langle Q_3^2\rangle/\langle Q_3^2\rangle=0.35$,

\end{itemize}
where $Q_3$ is the electric octupole operator with $e_\pi=e_\nu$:
\begin{align}
    Q_3=\sum_{i=1}^{A}e_{i}\,r_i^3Y_{30}(\theta_i,\phi_i) \,.
\end{align}
{The first $3^-$ state carries 78\% of the sum rule value, while six states carry 92\%.} 
The value of $\sigma\langle Q_3^2\rangle/\langle Q_3^2\rangle$ is consistent with the
ones we have found in the case of the quadrupole vibrators. Nevertheless, there is no experimental evidence of the existence of the two-octupole-phonon multiplet, hence we should rather speak of octupole {\it correlations} of the ground state. 

The experimental $B(E3;0^+\rightarrow3^-)=20400\,e^2\,\text{fm}^6$ suggests effective octupole charges 
$e_{\pi}+e_{\nu}=1.7$, 
quite close to the standard
values of the quadrupole effective charges in this valence space, $e_{\pi}+e_{\nu}=1.77-2.0$.

\section{Shape invariants convergence as a sum over intermediate states}
\label{Sec:Convergence}

The approach presented in this work allows us to exactly compute shape invariants. However, sum-rule states are not eigenstates of the Hamiltonian, and the only method to access shape invariants experimentally is through the intermediate-state expansion~\cite{henderson2020convergence}, see Appendix~\ref{App:intermediate}. Here we combine both approaches to analyze the convergence of the intermediate-state sums with respect to the exact sum-rule results, taking the $^{48}$Cr $2^+_1$ state as a test case. For $J_i=2$, we have intermediate states with $J=0$ to $J=4$, including the odd values $J=1$ and $J=3$. We compute the 49 lowest states of each $J$ with the Lanczos method~\cite{Shellmodel}, together with all the reduced $E2$ matrix elements between them, and calculate the shape invariants as a function of the number of the intermediate states summed. In order to assess the role of the odd-$J$ states, we also show the results obtained with the even $J=0,2,4$ intermediate states only.

Figure~\ref{Fig:Convergence_48Cr_J2} presents the convergence of $\beta$, $\cos(3\gamma)$, the relative dispersions of $Q^2$ and $Q^3$, and their relative covariance $\delta_{\rm CV}$, as a function of the number of intermediate states summed. Figure~\ref{Fig:Convergence_48Cr_J2}(a) shows that $\beta$ converges rapidly: the lowest state of each $J$ already gives 91\% of the exact $\beta$ (83\% of $\langle Q^2\rangle$) and with six states of each $J$ the result reaches 98\% of $\beta$ (97\% of $\langle Q^2\rangle$). The odd-$J$ states carry only 4\% of the $E2$ strength of the $2^+_1$ state, so that neglecting them barely changes $\beta$, which then converges to 97\% of the exact value. In contrast, Fig.~\ref{Fig:Convergence_48Cr_J2}(b) highlights that the odd-$J$ states are essential for $\cos(3\gamma)$. Including them, $\cos(3\gamma)$ is within 4\% of the exact value with six states of each $J$, giving $\gamma=12.5\degree$ instead of the exact $\gamma=11.6\degree$, and with ten states $\gamma$ is reproduced within $0.2\degree$. In contrast, without odd $J$ values, the sums converge to $\gamma\simeq6\degree$,  which corresponds to the result omitting odd-$J$ doorways in the sum-rule method, see Sec.~\ref{sec:doorway}. 

The dispersions and the covariance, shown in Figs.~\ref{Fig:Convergence_48Cr_J2}(c)--(e), converge more slowly. With six states of each $J$, the intermediate-state sums recover 86\% of the relative dispersion of $Q^2$, related to $\Delta\beta/\beta$, 66\% of the relative dispersion of $Q^3$, and 62\% of $\delta_{\rm CV}$, both entering $\Delta\gamma$ through Eq.~\eqref{eq:sigma_cos}. With twenty states of each $J$ these values increase to 97\%, 91\% and 92\%, respectively. Neglecting the odd-$J$ states, $\sigma\langle Q^2\rangle/\langle Q^2\rangle$ overshoots the exact value by 5\%, and $\sigma\langle Q^3\rangle/\vert\langle Q^3\rangle\vert$ and $\delta_{\rm CV}$ remain at 88\% and 87\% of the exact values. The small differences that remain for the full calculation are due to the odd-$J$ strength: the 49 lowest $1^+$ and $3^+$ states only collect 84\% and 82\% of the corresponding sum rules, with the rest of the strength fragmented over higher-energy states. Thus we stress the importance of odd-$J$ contributions for the $Q^3$, $Q^5$, and $Q^6$ invariants.

Overall, Fig.~\ref{Fig:Convergence_48Cr_J2} shows that a handful of intermediate states of each $J$ are sufficient to obtain $\beta$ and $\gamma$ for the $^{48}$Cr $2^+_1$ state, provided that the odd-$J$ states are included. The dispersions require a considerably larger number of states. Since the $E2$ transitions to odd-$J$ states are weak, they are hard to measure, limiting the experimental determination of $\gamma$ for $J>0$ states. Nonetheless, this analysis is nucleus dependent, and we expect $^{48}$Cr to be a rather favorable case. For nuclei with complex structure, such as shape coexistence or large triaxiality, more intermediate states may be needed to obtain converged values for the shape invariants.

\section{Summary and outlook}
\label{Sec:summary}
We present a novel exact method to calculate the shape invariants $\langle Q^2 \rangle$ to $\langle Q^6 \rangle$ for nuclear states with any angular momentum, including half-integer values for odd-mass nuclei. We exploit the properties of the quadrupole operator to obtain the shape invariants from doorway states built by successive applications of $Q_2$, and from the $Q^2$ operator.

We use this framework to obtain deformation parameters $\beta$ and $\gamma$, including their dispersion,  within the nuclear shell model in several cases of interest: the yrast rotational bands in $^{48}$Cr and $^{49}$Cr; the shape-coexisting ground state,  normal-deformed, and superdeformed bands in $^{40}$Ca; and the vibrational $^{124}$Te, together with the octupole invariants of the $^{40}$Ca ground state. Our results confirm that the states previously assigned to these rotational bands clearly present the same intrinsic state, up to the onset of backbending, in terms of $\beta$ and $\gamma$, even though the dispersion of these quantities is sizeable. Furthermore, our comparison of $^{40}$Ca shape invariants and intrinsic deformed HFB basis states in a PGCM calculation shows a remarkable agreement for both $\beta$ and $\gamma$. This further establishes the consistent description of nuclear deformation in the laboratory and intrinsic frames of reference. 

In agreement with previous work, we conclude that no defined shape can be assigned to the $^{40}$Ca ground state, due to non-vanishing $\beta$ and $\gamma$ values with large dispersions---indeed, here $\gamma$ is undefined. For this state, we also explore its octupole correlations by calculating the octupole shape invariant.
% while the deformation of the other $^{40}$Ca states we have studied, including their triaxiality, stems from $n$p-$n$h configurations across the $sd$-$pf$ space. 
Further, we discuss the limits of assigning $\beta$ and $\gamma$ to nuclear states by studying the vibrational nucleus $^{124}$Te. For the $^{48}$Cr $2^+_1$ state, the experimentally accessible sum over intermediate states reproduces $\beta$ and $\gamma$, provided that odd $J$ values are included, with a handful of states of each $J$. In contrast, the dispersions of $\beta$ and $\gamma$ require many more states.

This work opens up multiple avenues of research, besides the straightforward application to other relevant nuclei. For instance, the study of the octupole invariants started here for the $^{40}$Ca ground state could be extended to excited states and to higher-order octupole invariants. In addition, we also plan to use shape invariants to describe deformation in nuclei computed within the valence-space in-medium similarity renormalization group using chiral effective field theory Hamiltonians. 
%Next, the possibility of calculating $\langle Q^6\rangle$ from applying twice the three-body $Q^3$ operator, analogous to the  $\langle Q^4\rangle$ method described in this work. 

\acknowledgments
Many thanks are due to Fr\'ed\'eric Nowacki, Tomás Rodríguez and Lars Zurek for their help in many phases of this investigation.
This work has been supported by MCIN/AEI/10.13039/501100011033 from the following grants: PID2023-147112NB-C22, PID2024-159559NBC21, CEX2024-001451-M to the “Unit of Excellence María de Maeztu 2025-2031” award to the Institute of Cosmos Sciences, and CEX2025-001574-S within the Severo Ochoa program, and the Generalitat de Catalunya, through the predoctoral program AGAUR-FI ajuts Joan Oró 2025 FI (2025 FI-1 01213)  de la Secretaria d’Universitats i Recerca cofunded by FSE+ 2021-2027.

%The authors acknowledge the use of AI (Claude, Anthropic) to correct linguistics, improve the figures, check the analytical derivations as well as implementing the necessary tools to compute the shape invariants (benchmarked appropriately for selected cases).

%\clearpage    % Flush any remaining two-column floats
%\onecolumn    % Switch layout to single column
\appendix     % Start appendix numbering (A, B, C...)

\section{Intermediate-state expansion}\label{App:intermediate}
Shape invariants can be calculated by inserting the completeness relation between the coupled $Q_2$ operators. This leads to an infinite sum of products of nuclear matrix elements. In Sec.~\ref{Sec:Convergence} we employ the following expressions~\cite{henderson2020convergence} to compute the shape invariants $\langle Q^n\rangle$ of a state $J_i$ within the intermediate-state expansion:
\begin{align}
    \langle Q^2  \rangle=&\frac{\sqrt{5}(-1)^{2J_i}}{\sqrt{2J_i+1}}\sum_t \redMs{i}{Q_2}{t} \redMs{t}{Q_2}{i}  \ \sixJ{2}{2}{0}{J_i}{J_i}{J_t}\ , \label{eq:A_Q2}\\
    \langle Q^3 \rangle =& \frac{\sqrt{5}(-1)^{2J_i}}{2J_i+1}\sum_{t,u} \redMs{i}{Q_2}{u} \redMs{u}{Q_2}{t} \redMs{t}{Q_2}{i} \sixJ{2}{2}{2}{J_i}{J_t}{J_u}\ , \label{eq:A_Q3}\\
    \langle Q^4 \rangle =& \frac{5}{2J_i+1}\sum_{r,t,u} \redMs{i}{Q2}{t} \redMs{t}{Q2}{r} \redMs{r}{Q2}{u} \redMs{u}{Q2}{i}\nonumber 
     \\ &\times\sixJ{2}{2}{0}{J_i}{J_r}{J_t}\sixJ{2}{2}{0}{J_i}{J_r}{J_u}, \label{eq:A_Q4}\\
     \langle Q^5 \rangle =& \frac{5\sqrt{5}}{2J_i+1}\sum_{r,t,v,w} \redMs{i}{Q2}{t} \redMs{t}{Q2}{r} \redMs{r}{Q2}{v} \redMs{v}{Q2}{w} \redMs{w}{Q2}{i}(-1)^{J_w+J_i}  \nonumber 
     \\ &\times\sixJ{2}{2}{0}{J_i}{J_r}{J_t}\sixJ{2}{2}{0}{J_i}{J_r}{J_w}\sixJ{2}{2}{2}{J_w}{J_r}{J_v}, \label{eq:A_Q5}\\
     \langle Q^6 \rangle =& \frac{{25}}{2J_i+1}\sum_{r,u,t,v,w} \redMs{i}{Q2}{u} \redMs{u}{Q2}{t} \redMs{t}{Q2}{r} \redMs{r}{Q2}{v} \redMs{v}{Q2}{w} \redMs{w}{Q2}{i}  \nonumber 
     \\ &\times(-1)^{2J_i+J_t+J_w}\sixJ{2}{2}{0}{J_i}{J_r}{J_t}\sixJ{2}{2}{2}{J_i}{J_t}{J_u} \nonumber \\  &\times\sixJ{2}{2}{0}{J_i}{J_r}{J_w}\sixJ{2}{2}{2}{J_w}{J_r}{J_v}\ , \label{eq:A_Q6}
\end{align}
where $\redMs{a}{Q_2}{b}=\langle a\Vert Q_2\Vert b\rangle$ are reduced matrix elements, with $B(E2;a\to b)=\redMs{a}{Q_2}{b}^2/(2J_a+1)$ and $\redMs{b}{Q_2}{a}=(-1)^{J_a-J_b}\redMs{a}{Q_2}{b}$. The 6$j$ symbols with a zero restrict the state $r$ to $J_r=J_i$.
We note that the invariants defined in Ref.~\cite{henderson2020convergence} relate to those of this article by,
\begin{align}
    \langle Q^3\text{cos}(3\gamma) \rangle=&-\sqrt{\frac{7}{2}}\langle Q^3 \rangle\ , \\
    \langle Q^5\text{cos}(3\gamma) \rangle=&-\sqrt{\frac{7}{2}}\langle Q^5 \rangle\ , \\
    \langle Q^6\text{cos}^2(3\gamma) \rangle=&\frac{7}{2}\langle Q^6 \rangle\ ,
\end{align}
where the factors come from the Clebsch-Gordan coefficient $\langle 2\,0\,2\,0\vert 2\,0\rangle=-\sqrt{2/7}$ of the coupling $[Q_2\times Q_2]^2$, which is absorbed in the normalization of Ref.~\cite{henderson2020convergence}.

\section{Derivation of the $b_{J'}$ and $c_{J'J''}$ coefficients}\label{App:bc}

The derivation relies on a closure relation. Inserting the complete set of eigenstates $\vert J_\alpha\rangle$ with angular momentum $J$ after $Q_2$ acts on a state $\vert J_\delta\rangle$, the sum collapses onto a single doorway,
\begin{align}
\sum_\alpha\langle k\Vert X\Vert J_\alpha\rangle\langle J_\alpha\Vert Q_2\Vert J_\delta\rangle=\langle k\Vert X\Vert \overline{J}\rangle\langle \overline{J}\Vert Q_2\Vert J_\delta\rangle\, , \label{eq:closure}
\end{align}
for any operator $X$ and state $k$, with $\vert\overline J\rangle\propto\sum_\alpha\langle J_\alpha\Vert Q_2\Vert J_\delta\rangle\vert J_\alpha\rangle$ and normalized. The main steps are,
\begin{enumerate}
\item Since $Q^2$ and $Q^3$ are scalars, $Q^n\vert J_i\rangle=\hat J_i^{-1}\sum_\alpha\vert J_{i,\alpha}\rangle\langle J_{i,\alpha}\Vert Q^n\Vert J_i\rangle$, where $\alpha$ runs over all states with angular momentum $J_i$.
\item The reduced matrix elements of the coupled products are
\begin{align}
\langle a\Vert[Q_2\times Q_2]^k\Vert b\rangle=&(-1)^{k+J_a+J_b}\hat k\sum_c\sixJ{2}{2}{k}{J_b}{J_a}{J_c}\nonumber\\
&\times\langle a\Vert Q_2\Vert c\rangle\langle c\Vert Q_2\Vert b\rangle\, ,
\end{align}
with $k=0$ for $Q^2$ and for the outer coupling of $Q^3$, where $\sixJ{2}{2}{0}{J_i}{J_i}{J'}=(-1)^{J_i+J'}/(\sqrt5\,\hat J_i)$, and $k=2$ for the inner coupling $[Q_2\times Q_2]^2$ of $Q^3$, which gives the $6j$ symbol in $c_{J'J''}$.
\item Equation~\eqref{eq:closure} applied to each intermediate sum generates doorways $\vert\overline{J'}\rangle$ and $\vert\overline{J''}_{J'}\rangle$, and applied to the sum over $\alpha$ of step 1 gives $\vert\overline{J_i''}_{J'}\rangle$ or $\vert\overline{J_i'''}_{J''J'}\rangle$.
\item Reduced matrix elements relate to amplitudes as $\langle\overline{J_f}\Vert Q_2\Vert J\rangle=\hat J A(J\to J_f)$, Eq.~\eqref{eq:amp_def}. Collecting all phases and factors gives Eqs.~\eqref{eq:Q2psi} and~\eqref{eq:Q3psi}.
\end{enumerate}
For $Q^2=\sqrt5\,[Q_2\times Q_2]^0$, steps 1 and 2 give
\begin{align}
Q^2\vert J_i\rangle=&\ \frac{(-1)^{2J_i}}{2J_i+1}\sum_{J'}(-1)^{J_i+J'}\sum_{\alpha,\delta}\vert J_{i,\alpha}\rangle\nonumber\\
&\times\langle J_{i,\alpha}\Vert Q_2\Vert J'_\delta\rangle\langle J'_\delta\Vert Q_2\Vert J_i\rangle\, ,
\end{align}
where $\delta$ runs over all states with angular momentum $J'$. Applying Eq.~\eqref{eq:closure} first to the sum over $\delta$ and then to the sum over $\alpha$, we find,
\begin{align}
Q^2\vert J_i\rangle=&\ \frac{(-1)^{2J_i}}{2J_i+1}\sum_{J'}(-1)^{J_i+J'}\langle\overline{J_i''}_{J'}\Vert Q_2\Vert\overline{J'}\rangle\nonumber\\
&\times\langle\overline{J'}\Vert Q_2\Vert J_i\rangle\,\vert\overline{J_i''}_{J'}\rangle\, ,
\end{align}
and 
%with $\langle\overline{J'}\Vert Q_2\Vert J_i\rangle=\hat J_iA(J_i\to J')$ and $\langle\overline{J_i''}_{J'}\Vert Q_2\Vert\overline{J'}\rangle=\hat J'A(J'\to J_i'')$ one obtains 
with $(-1)^{2J_i}(-1)^{J_i+J'}=(-1)^{J'-J_i}$, step 4 gives Eq.~\eqref{eq:Q2psi} with the coefficients $b_{J'}$. The derivation of $c_{J'J''}$ is analogous, with the additional inner coupling $[Q_2\times Q_2]^2$ and a third application of Eq.~\eqref{eq:closure}; the phases of the outer and inner couplings combine into $(-1)^{2J_i+2J'}=1$.

\section{Doorway diagrams}\label{App:diagrams}

Here we explain the diagrams in Fig.~\ref{fig:doorway} in more detail:

\textit{Levels.} States are arranged in rows, from bottom to top, according to the number of applications of $Q_2$: the initial state $\vert J_i\rangle$ at the bottom, followed by the doorways $\vert\overline{J'}\rangle$, $\vert\overline{J''}_{J'}\rangle$ and $\vert\overline{J'''}_{J''J'}\rangle$. Each action of $Q_2$ changes the angular momentum by at most two units.

\textit{Arrows.} Each arrow represents one application of $Q_2$ and carries the amplitude of Eq.~\eqref{eq:amp_def} between the two states it connects. A diagram for $\langle Q^n\rangle$ contains exactly $n$ arrows that connect consecutive levels. In the alternative routes of Appendix~\ref{App:alternative}, the middle arrow instead connects two doorways of the same level. When both doorways coincide, the arrow carries the state's $Q_{\rm spec}$.

\textit{Bra and ket.} The invariant is decomposed as $\langle Q^n\rangle=\langle Q^kJ_i\vert Q^{n-k}J_i\rangle$, where $Q^{n-k}$ is $Q^2$ or $Q^3$ and $Q^k$ is $Q^2$, $Q^3$, or the identity ($k=0$, for $\langle Q^2\rangle$ and $\langle Q^3\rangle$). The arrows of the ket start at $\vert J_i\rangle$ and point upwards; while those of the bra point downwards and end at $\vert J_i\rangle$. Since $Q^2$ and $Q^3$ are scalars, the last states reached by the bra and by the ket have angular momentum $J_i$.

\textit{Overlaps.} The final states of the bra and of the ket are connected by an overlap (dashed line), which multiplies the diagram. For $k=0$ this is the overlap of the final doorway with $\vert J_i\rangle$. Otherwise, the overlap involves two doorways of the same level, as for $\langle Q^4\rangle$, $\langle Q^5\rangle$ and $\langle Q^6\rangle$ in Fig.~\ref{fig:doorway}.

\textit{Weights.} Each $Q^2$ and $Q^3$ path contributes, additionally, with its coefficient in Eqs.~\eqref{eq:Q2psi}--\eqref{eq:Q3psi}.

\textit{Summation.} The invariant is obtained by summing over all possible paths, {\it i.e.} over all doorways with intermediate angular momenta allowed in both the bra and the ket.

\section{Alternative routes for $\langle Q^2\rangle$, $\langle Q^3\rangle$, $\langle Q^5\rangle$}\label{App:alternative}

\begin{figure}[t]
\centering
\includegraphics[width=\linewidth]{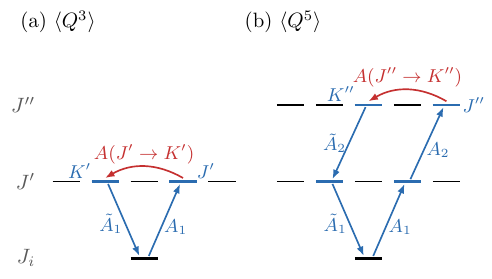}
\caption{\label{fig:doorway_alt}Alternative routes for (a) $\langle Q^3\rangle$, Eq.~\eqref{eq:Q3_alt}, and (b) $\langle Q^5\rangle$, Eq.~\eqref{eq:Q5_alt}, with the same conventions as in Fig.~\ref{fig:doorway}. Upward arrows indicate amplitudes from $\vert J_i\rangle$ and downward arrows those back to $\vert J_i\rangle$, with $\tilde A_1=A(K'\to J_i)$ and $\tilde A_2=A(K''\to K')$. The red curved arrows are the middle amplitudes between doorways of the same level: (a) $A(J'\to K')$, between the first-level doorways $\vert\overline{J'}\rangle$ and $\vert\overline{K'}\rangle$, and (b) $A(J''\to K'')$, between the second-level doorways $\vert\overline{J''}_{J'}\rangle$ and $\vert\overline{K''}\rangle\equiv\vert\overline{J_i''}_{K'}\rangle$. When the two doorways coincide, the middle amplitude is given by their $Q_{\rm spec}$.}
\end{figure}

For $\langle Q^2\rangle$, we can replace the intermediate state $t$ in Eq.~\eqref{eq:A_Q2} by doorway states, which together with $M_{it}=(-1)^{J_i-J_t}M_{ti}$ and Eq.~\eqref{eq:amp} for the sum rule, leads to,
\begin{align}
\langle Q^2\rangle=\sum_{J'}\text{SR}(J_i\to J')\, .
\label{eq:Q2_alt}
\end{align}
Likewise, the odd invariants can also be obtained by replacing  $t,u$ in Eq.~\eqref{eq:A_Q3} and $t,r,v,w$ in Eq.~\eqref{eq:A_Q5} by doorway states. The sums then collapse onto closed loops of amplitudes that start and end in $\vert J_i\rangle$,
\begin{align}
\langle Q^3\rangle=&\ \sqrt5\,(-1)^{2J_i}\hat J_i^{-1}\sum_{J',K'}\hat J'\hat K'\sixJ{2}{2}{2}{J_i}{J'}{K'}\nonumber\\
&\times A(J_i\to J')\,A(J'\to K')\,A(K'\to J_i)\, , \label{eq:Q3_alt}\\
\langle Q^5\rangle=&\ \frac{\sqrt5}{2J_i+1}\sum_{J',J'',K'}(-1)^{J_i+K'}\hat J'\hat J''\hat K'\sixJ{2}{2}{2}{J_i}{J'}{J''}\nonumber\\
&\times A(J_i\to J')\,A(J'\to J'')\,A(J''\to K'')\nonumber\\
&\times A(K''\to K')\,A(K'\to J_i)\, , \label{eq:Q5_alt}
\end{align}
where in Eq.~\eqref{eq:Q3_alt} $\vert\overline{J'}\rangle$ and $\vert\overline{K'}\rangle$ are first-level doorways, and in Eq.~\eqref{eq:Q5_alt} $\vert\overline{J''}\rangle\equiv\vert\overline{J''}_{J'}\rangle$ and $\vert\overline{K''}\rangle\equiv\vert\overline{J_i''}_{K'}\rangle$ are second-level doorways, with $K''=J_i$, while $J''$ runs over all values allowed by angular momentum coupling. The amplitudes are defined as in Eq.~\eqref{eq:amp_def}, also for downward steps, $A(K''\to K')=\hat K''^{-1}\langle\overline{K'}\Vert Q_2\Vert\overline{K''}\rangle$. The middle amplitudes, $A(J'\to K')$ and $A(J''\to K'')$, connect two doorways of the same level. For the diagonal terms, $K'=J'$ in Eq.~\eqref{eq:Q3_alt}, and $K'=J'$, $J''=J_i$ in Eq.~\eqref{eq:Q5_alt}, the two doorways coincide and the middle amplitude is given by their spectroscopic quadrupole moment:
\begin{align}
A(\overline J\to\overline J)=\sqrt{\frac{5}{16\pi}}\,\frac{Q_{\rm spec}(\overline J)}{\langle J J\,20\vert J J\rangle}\, .
\end{align}
Equations~\eqref{eq:Q2_alt},~\eqref{eq:Q3_alt} and~\eqref{eq:Q5_alt} do not require any overlap, and are equivalent to Eqs.~\eqref{eq:Q2},~\eqref{eq:Q3} and~\eqref{eq:Q5}.

\bibliography{ref_40Ca.bib}

\end{document}